\documentclass[11pt]{article}
\usepackage[margin=1in]{geometry}
\usepackage{amsmath,amssymb,amsthm}
\usepackage{booktabs}
\usepackage{enumitem}
\usepackage{tikz}
\usepackage{setspace}
\usepackage[colorlinks=true,linkcolor=blue,citecolor=blue,urlcolor=blue]{hyperref}
\hypersetup{pdftitle={The Booby Trap Game on Trees and Beyond},pdfauthor={Salim Rostami}}

\newtheorem{theorem}{Theorem}
\newtheorem{lemma}{Lemma}
\newtheorem{proposition}{Proposition}
\newtheorem{corollary}{Corollary}
\theoremstyle{definition}
\newtheorem{definition}{Definition}
\theoremstyle{remark}
\newtheorem{remark}{Remark}
\newtheorem{observation}{Observation}
\theoremstyle{definition}
\newtheorem{examplex}{Example}
\newenvironment{example}[1][]{\begin{examplex}[#1]}{\hfill$\diamond$\end{examplex}}
\newenvironment{excont}[1]{\par\smallskip\noindent\textbf{Example~\ref{#1} (continued).}\ }{\hfill$\diamond$\par\smallskip}
\newcommand{\extreecoords}{%
\coordinate (c) at (0,0); \coordinate (u) at (-1,0);
\path (u) ++(160:4) coordinate (tA); \path (u) ++(235:1) coordinate (tB);
\path (c) ++(28:5) coordinate (e2); \path (c) ++(-28:5) coordinate (e3); \path (c) ++(270:2) coordinate (e4);}

\newcommand{\pos}[1]{\left(#1\right)^{+}}

\newcommand{\Vp}{V_{\mathrm{part}}}
\newcommand{\ecpart}[1]{%
\setcounter{#1}{0}%
\expandafter\renewcommand\csname the#1\endcsname{EC.\arabic{#1}}%
\expandafter\def\csname theH#1\endcsname{EC.\arabic{#1}}}

\title{The Booby Trap Game on Trees and Beyond}
\author{Salim Rostami\thanks{IESEG School of Management, Univ. Lille, CNRS, UMR 9221 - LEM - Lille Economie Management, 3 Rue de la Digue, 59000 Lille, France, s.rostami@ieseg.fr.}}
\date{December 2026}
\begin{document}
\maketitle

\begin{abstract}
In the booby trap game of Lidbetter and Lin, a defender hides one trap on a
network. An attacker chooses a connected region without knowing the trap's
location and earns its length if it avoids the trap and zero otherwise.
How much can the attacker lose by randomizing over the regions of a single
connected partition?
We formulate the best partition guarantee as an optimization problem over
integral partitions. Its fractional relaxation, in which regions may overlap
but their weights sum to one at every point, gives the unrestricted game value.
On trees, integral and fractional partitions yield the same value.
We resolve the conjecture of Lidbetter and Lin by constructing an optimal
integral partition at a centroid and a matching defense. The result holds
for arbitrary finite nonnegative reward measures.
On general networks, the best integral partition guarantees at least
$8/(10-\sqrt{2})$ (approximately $93.18\%$) of the game value.
This guarantee improves to $26/27$ on networks with a centroid.
Both bounds are sharp.
For length rewards, we construct strategies for both players that certify
these bounds in linear time, although deciding whether the game value reaches
$1/4$ of the total network length is NP-hard.
\end{abstract}

\section{Introduction}

In the network booby trap game of Lidbetter and Lin~\cite{LL26}, a defender hides a trap at one
point. An attacker who knows the network but cannot see the trap chooses a connected region.
The attacker earns its length if the region avoids the trap and nothing otherwise.
One simple policy is to partition the network into disjoint connected regions and choose one at random.
Once the partition is fixed, the game reduces to a finite one in which the attacker chooses a region
and the defender chooses which region to trap. 
How much more could the attacker guarantee by allowing the regions to overlap?

Consider a shellfish reserve consisting of a network
of tidal creeks. A fisheries officer chooses a concealed
observation point, while a poacher travels through the
creeks by boat, collecting shellfish along the way.
Assuming a uniform yield per unit length, the potential
harvest is proportional to the length of the waterways
covered. If the boat passes the officer's location,
however, the entire catch is confiscated.
Similar trade-offs arise in the surveillance of public
facilities~\cite{LL26} and in cyber deception through
honeypot placement~\cite{AKL20}. We allow rewards to
vary across locations, including rewards concentrated
at individual points.

For length rewards, Lidbetter and Lin~\cite{LL26} show that with one trap, the game 
value---the supremum of the expected
payoffs the attacker can guarantee---is at most $1/4$ of the total
length, with equality on two-connected networks. For trees and, more generally, 
for networks with a centroid, they establish upper and lower bounds whose
ratio is at most $27/25$ \cite[Corollary~2 and Section~4.5]{LL26}.
Their lower bound comes from partitions built around a centroid,
a point whose removal leaves no component with more than half the total length.
They show that such a partition is optimal on symmetric stars and on stars with three arcs,
and conjecture that every tree admits an optimal centroid partition.

\subsection{Our contributions}
Let $V$ denote the value of the one-trap game and $\Vp$ the best
guarantee the attacker can obtain by randomizing over the regions of a single partition.
We prove that $\Vp=V$ on every tree and construct an optimal partition at a centroid
and a matching defense (Theorem~\ref{thm:tree}). For length rewards, this settles
the conjecture of Lidbetter and Lin~\cite{LL26}. Our construction applies to any
finite nonnegative reward measure. Given a centroid, defined in terms of
reward rather than length, the attacker needs only the
total reward and the reward of each component to choose an optimal partition.
Our defense also uses the distribution of rewards within each component.

We formulate $\Vp$ as an optimization problem over
integral partitions. Its fractional relaxation allows
connected regions to overlap, provided that the weights
of the regions containing any given point sum to one.
We show that this relaxation yields the unrestricted
game value $V$ on every network (Proposition~\ref{prop:fractional}).
On trees, the subtree packing theorem of B\'ar\'any, Edmonds and Wolsey~\cite{BEW86}
explains why the relaxation is exact (Remark~\ref{rem:packing}).

On networks with cycles, allowing regions to overlap
can strictly improve the attacker's guarantee. We show that the
best partition guarantees at least $8/(10-\sqrt{2})$ (approximately $93.18\%$) of
$V$ on every network. 
For networks with a centroid, we improve the guarantee of $25/27$ implied by Lidbetter
and Lin~\cite{LL26} to $26/27$ (Theorem~\ref{thm:ratio}).
For length rewards, both of our bounds are sharp. 
The centroid bound is attained, whereas the general
bound is approached only in the limit (Corollary~\ref{cor:stability}(a)).
The guarantees extend
to general reward measures and to graphs with vertex weights (Theorem~\ref{thm:weighted}).

For length rewards, we construct a partition strategy 
and a defense in $O(m)$ arithmetic operations, where $m$ is the number of arcs. 
The two strategies provide lower and upper bounds on $V$
that certify the approximation guarantees. 
On trees the bounds coincide, so both strategies are optimal (Corollary~\ref{cor:algorithm}). 
Yet even on planar networks of maximum degree three, it is NP-hard to decide whether $V$ 
reaches $1/4$ of the total length (Proposition~\ref{prop:hard}).

Table~\ref{tab:loss} illustrates how network structure affects the loss from using
a single partition. Turning the three arms of a symmetric star into loops leaves
$\Vp$ unchanged but increases $V$. Replacing their common node by a small triangle
can increase the loss further. 
When the triangle has sides of length $1/40$ and
each loop has unit length, all arc lengths are
rational, yet the game value is irrational and
every optimal attack has infinite support
(Proposition~\ref{prop:irrational}).


\begin{table}[ht]
\centering
\tikzset{netpic/.style={line cap=round,line join=round,thick,baseline=(current bounding box.center)},
  junction/.style={circle,fill,inner sep=0pt,minimum size=3.2pt},
  tloop/.style={insert path={.. controls +(#1-32:.8) and +(#1+32:.8) .. ++(0,0)}}}
\begin{tabular}{@{}lcccc@{}}
\toprule
\rule[-.66cm]{0pt}{1.42cm}&
\begin{tikzpicture}[netpic]
\foreach \a in {90,210,330} \draw (0,0)--(\a:.55);
\node[junction] at (0,0) {};
\end{tikzpicture}
&

\begin{tikzpicture}[netpic]
\foreach \a in {90,210,330} \draw (0,0) [tloop=\a];
\node[junction] at (0,0) {};
\end{tikzpicture}
&
\multicolumn{2}{c}
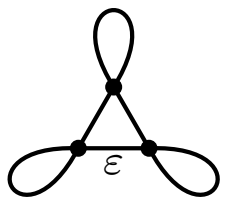
{%
\begin{tikzpicture}[netpic]
\coordinate (a) at (90:.27); \coordinate (b) at (210:.27); \coordinate (c) at (330:.27);
\draw (a)--(b)--(c)--cycle;
\foreach \p/\a in {a/90,b/210,c/330} \draw (\p) [tloop=\a];
\foreach \p in {a,b,c} \node[junction] at (\p) {};
\node[font=\scriptsize,inner sep=1pt,below] at (0,-.135) {$\varepsilon$};
\end{tikzpicture}}\\
& Star & Three loops & $\varepsilon=1/40$ & $\varepsilon\to0$\\
\midrule
$\Vp$ & $2/9$ & $2/9$ & $378/1681$ & $2/9$\\
$V$ & $2/9$ & $3/13$ & $0.23705\ldots$ & $(10-\sqrt{2})/36$\\
Relative loss & $0\%$ & $3.7\%$ & $5.1\%$ & $6.8\%$\\
\bottomrule
\end{tabular}
\caption{Best partition guarantees, game values and relative losses $1-\Vp/V$ for
one trap. Arms and loops have length $1$ and the triangle has sides of length
$\varepsilon$, before scaling each network to unit total length.
The star result is due to Lidbetter and Lin~\cite[Theorem~6]{LL26}. Our results
for the three loops follow from Propositions~\ref{prop:bouquet} and~\ref{prop:bestpart}.
The last two columns follow from Proposition~\ref{prop:irrational} and
Theorem~\ref{thm:ratio}(c), respectively.}
\label{tab:loss}
\end{table}

\begin{samepage}
\subsection{Related literature}
In a search game, a searcher typically tries to find
a hidden object or opponent (Alpern and Gal~\cite{AG03}, Hohzaki~\cite{Hoh16}).
In a booby trap game, the searcher seeks to avoid the hidden objects~\cite{LL26}.
In the box game of Lidbetter and Lin~\cite{LL20}, opening a trapped box costs the
searcher all rewards collected so far. Once the attacker fixes a partition in our
game, the regions play the role of boxes and the attacker opens just one.
Other games combine search with the risk of loss. In the gold-mine game, the searcher
must find the gold before the mine~\cite{BBR90}. In Lidbetter's search and rescue
game~\cite{Lid20}, each attempt to locate a target may end the search.
\par\end{samepage}

The size of the region chosen by a player is often prescribed, as in games of
ambush~\cite{Gar97} and the number hides game~\cite{BBF89}. In Garrec's hiding
games~\cite{Garr19}, detection depends on a prescribed distance between the players.
Here the attacker chooses how much of the network to include. 

In patrolling games the defender moves and the attacker chooses where and when to
attack~\cite{ABLP22,AMP11}. In network interdiction an inspector chooses an arc
and an evader chooses a path~\cite{WW95}. In the game of Akrida et al.~\cite{ADMS21}, the
defender scans a connected set of a prescribed number of nodes and the attackers choose 
individual nodes. In our game, the attacker chooses both the location and the size of the 
connected region, and its size determines the reward.

Several authors have quantified the cost of restricting a player's choice of strategy.
Bertsimas, Nasrabadi and Orlin~\cite{BNO16} give a sharp bound on the loss to an
interdictor who cannot randomize. Dahan, Sela and Amin~\cite{DSA22} use set covers
and set packings to construct inspection strategies and bound the inspector's loss
relative to equilibrium. Our bounds measure the loss from restricting the attacker
to a single partition regardless of the time available to compute it.

The choice of a partition connects our game to work on balanced connected
partitions of graphs~\cite{CSW07,DF85,STN90}. On trees, Perl and Schach~\cite{PS81}
maximize the weight of the lightest part for a prescribed number of connected parts.
In our game the attacker chooses both the number of parts and the probability of
selecting each one.

On a network without a centroid, the attacker can obtain the best partition guarantee
by dividing the network into two connected regions as close in length as possible
(Proposition~\ref{prop:bestpart}). Chleb\'ikov\'a~\cite{Chl96} studies connected
bipartitions of vertex-weighted graphs. One of her objectives is to maximize the
product of the weights of the two parts. When the total reward is one, this product
is exactly the attacker's guarantee for a given bipartition. Her approximation
guarantee is relative to the best connected bipartition. Ours is relative to the
unrestricted game value.

A related question is whether connected regions may share boundary points.
In the graphical cake-cutting problem of Bei and Suksompong~\cite{BS21}, agents may receive connected
pieces that share finitely many points. In our game a trap at just one shared point
would eliminate the reward from either piece. Our hardness proof builds on the work
of Deligkas et al.~\cite{DEGHO22} on dividing a network into two connected halves.

Section~\ref{sec:model} develops the partition formulation
and Section~\ref{sec:tree} solves the game on trees. Section~\ref{sec:cycles} proves
the sharp bounds on the loss from using a single partition. Section~\ref{sec:computation}
presents the algorithm and studies the difficulty of exact play.
Section~\ref{sec:extensions} treats general rewards and shows that with two traps
an attack using overlapping regions can outperform every partition strategy even
on a tree. The electronic companion gives the grid approximation, contains the
deferred proofs and solves a network left open by Lidbetter and Lin~\cite{LL26}
(Section~\ref{ec:n5}).

\section{Model and partition strategies}\label{sec:model}

We first define the network game and determine the best guarantee that the attacker can
get from a fixed partition. We then show that allowing fractional partitions recovers
the value of the unrestricted game. Finally, we describe the centroid partitions introduced
by Lidbetter and Lin~\cite{LL26} for trees.

\subsection{The network game}\label{sec:game}

A \emph{network} $Q$ is a finite connected metric graph. Each edge, called an \emph{arc},
is an interval of positive length whose endpoints are identified with its incident nodes.
We allow loops and parallel arcs. Subdividing an arc by inserting a node leaves the game
unchanged. A set is \emph{connected} if any two of its points can be joined by a path in
the set. A \emph{tree} is a network without cycles, and a \emph{star} is a tree whose arcs
all meet at one node.

We write $\lambda$ for length and $\nu$ for a finite nonnegative Borel measure on $Q$ of
positive total mass. The reward of a set $S$ is $\nu(S)$. Rewards may have a density along
arcs, be concentrated at individual points, or vanish on parts of the network. Unless
stated otherwise, $\nu=\lambda$. We normalize total length and total reward to one except
when we specify other units. Every connected set is measurable, since it consists of at
most two intervals of each arc (Section~\ref{app:value}).

The defender hides one trap at a point $x\in Q$. The attacker knows the network and its
rewards but cannot see the trap. The attacker chooses a connected set $S$ and receives
$\nu(S)$ from the defender if $x\notin S$ and nothing otherwise. The game is zero-sum.

Both players may randomize. A mixed \emph{defense} $\mu$ is a probability distribution
on $Q$, and a mixed \emph{attack} $\sigma$ is a random choice of a connected set $X$.
We write $u(\sigma,\mu)$ for the attacker's expected payoff when the players choose
independently. We replace $\sigma$ by $S$ when the attacker chooses a fixed set and
$\mu$ by $x$ when the defender chooses a fixed trap location.\footnote{We assume that
$\mathbf 1\{x\in X\}$ is jointly measurable in the random outcome and the point $x\in Q$.
For any attack $\sigma$, $u(\sigma,x)=\mathbb E[\nu(X)\mathbf 1\{x\notin X\}]$.}

A defense may assign positive probability to a single point (a \emph{point mass}) or
spread probability over an arc. A fixed set $S$ avoids the trap with probability
$1-\mu(S)$, so
\[
 u(S,\mu)=\nu(S)\bigl(1-\mu(S)\bigr).
\]
An attack is \emph{finite} if it chooses among finitely many connected sets $S$ with
probabilities $p_S$. Against a trap at $x$, only sets that avoid $x$ contribute to
the expected payoff. Thus,
\[
 u(\sigma,x)=\sum_{S:\,x\notin S}p_S\nu(S).
\]

An attack \emph{guarantees} $v$ if $u(\sigma,x)\ge v$ for every $x\in Q$, and a defense
guarantees $v$ if $u(S,\mu)\le v$ for every connected set $S$. We define the lower and
upper values of the game by
\[
 \underline v=\sup_{\sigma\ \mathrm{finite}}\inf_{x\in Q}u(\sigma,x),
 \qquad
 \overline v=\inf_\mu\sup_{S\ \mathrm{connected}}u(S,\mu).
\]
Lidbetter and Lin~\cite[Theorem~2]{LL26} establish that the game has a value for
length rewards and any number of traps. For one trap, Proposition~\ref{prop:value}
in the electronic companion proves $\underline v=\overline v$ for arbitrary reward
measures and shows that the defender has an optimal strategy. We denote the common
\emph{value} by $V(Q,\nu)$ and write $V(Q)$ when $\nu=\lambda$.

Finite attacks can guarantee any amount below the value. To see why no attack can
guarantee more, let $\mu^*$ be an optimal defense and let $\sigma$ be any attack.
We have
\[
 \inf_{x\in Q}u(\sigma,x)\le\int_Q u(\sigma,x)\,d\mu^*(x)
 =\mathbb E[u(X,\mu^*)]\le V(Q,\nu).
\]
The first inequality holds because the worst-case payoff cannot exceed the average payoff.
The equality follows from Tonelli's Theorem~\cite[Theorem~2.37(a)]{Fol99}, which 
allows us to interchange the order of averaging over attacks and trap locations.
The last inequality holds because every connected set earns at most $V(Q,\nu)$
against $\mu^*$. Attaining the value may require an attack with infinite support
(Proposition~\ref{prop:irrational}).

A \emph{partition strategy} is a finite attack that chooses among the parts of one finite
partition of $Q$ into connected sets. Its probabilities are arbitrary, and some may be
zero. Each point belongs to exactly one part. In particular, a boundary point between two
parts must be assigned to one of them even if it has zero reward, because it can hold the
trap. Let $\Vp(Q,\nu)$ denote the supremum of the guarantees of all partition strategies,
and write $\Vp(Q)$ for $\Vp(Q,\lambda)$. We omit the arguments of $V$ and $\Vp$ when the
network and its rewards are fixed. By definition,
\[
 \Vp\le V .
\]

\begin{figure}[ht]
\centering
\begin{tikzpicture}[every node/.style={font=\small}]
\extreecoords
\draw[thick] (c)--(u) node[midway,below]{$1$};
\draw[thick] (u)--(tA) node[midway,above]{$4$};
\draw[thick] (u)--(tB) node[midway,right=1pt]{$1$};
\draw[thick] (c)--(e2) node[midway,above left=-1pt]{$5$};
\draw[thick] (c)--(e3) node[midway,below left=-1pt]{$5$};
\draw[thick] (c)--(e4) node[midway,right]{$2$};
\fill (c) circle (2pt) node[above=3pt]{$x^{*}$};
\fill (u) circle (2pt) node[above=3pt]{$u$};
\node at (-3.2,-0.3) {$C_{1}$};
\node[right] at (e2) {$C_{2}$};
\node[right] at (e3) {$C_{3}$};
\node[below] at (e4) {$C_{4}$};
\end{tikzpicture}
\caption{The tree $\mathcal{T}$ of Example~\ref{ex:tree}. Lengths are in units of $1/18$. The point $x^{*}$ is the
centroid, and $C_{1},\dots,C_{4}$ are the components defined in Section~\ref{sec:centroid}.}\label{fig:tree}
\end{figure}
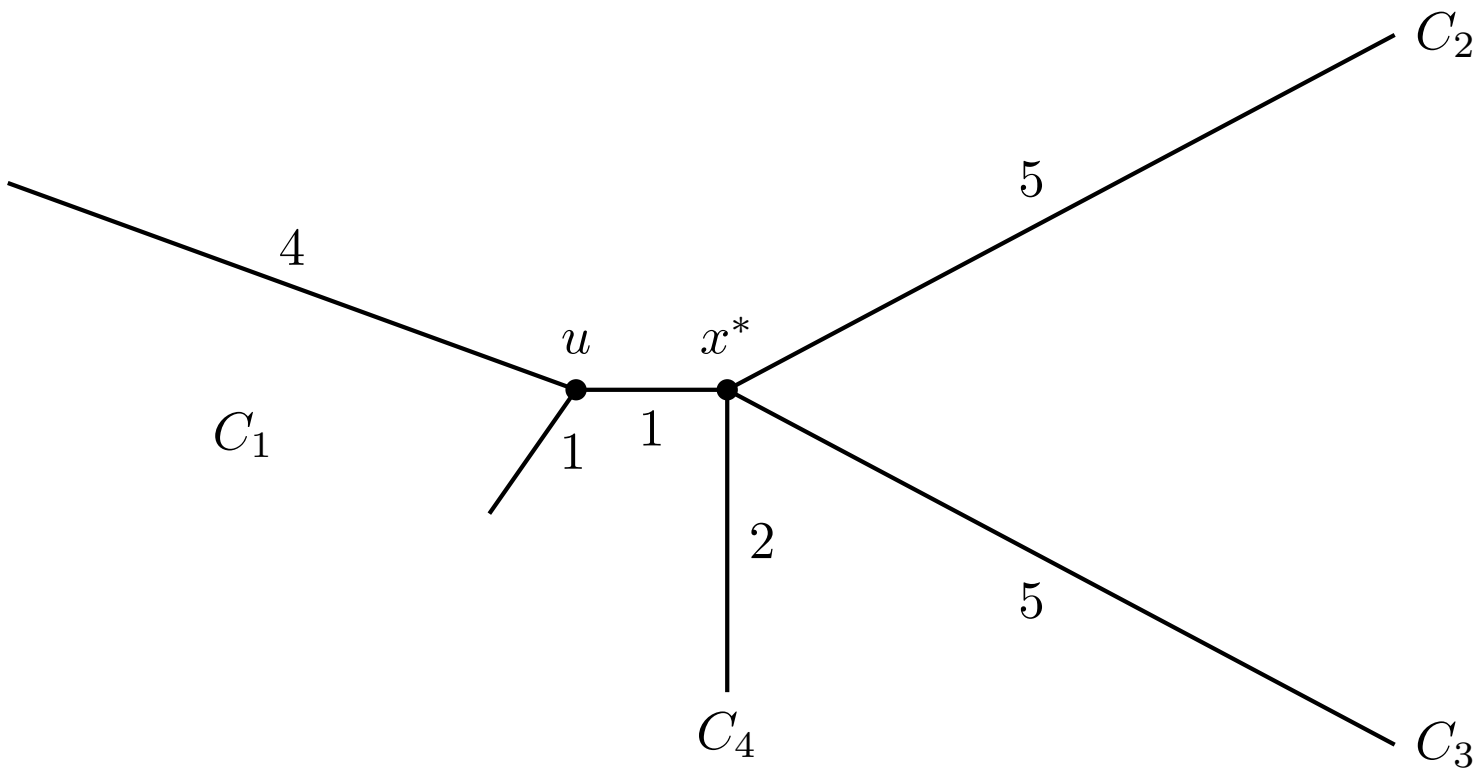

\begin{example}[A tree with $18$ units of length]\label{ex:tree}
Figure~\ref{fig:tree} shows the tree $\mathcal{T}$ that serves as a running example in
Sections~\ref{sec:model} and~\ref{sec:tree}. Rewards are lengths, and we measure lengths and
payoffs in units of $1/18$. Removing the node $x^{*}$ leaves four connected pieces of $6$, $5$,
$5$ and $2$ units. Let $S_{1}$ be the piece of $6$ units and let
$S_{2}=\mathcal{T}\setminus S_{1}$, which contains $x^{*}$ and has $12$ units. The attacker
chooses $S_{1}$ with probability $2/3$ and $S_{2}$ with probability $1/3$. A trap in $S_{1}$
leaves an expected payoff of $\tfrac13\cdot12=4$ units, and a trap in $S_{2}$ leaves
$\tfrac23\cdot6=4$ units. Hence $\Vp(\mathcal{T})\ge4/18=2/9$. Theorem~\ref{thm:tree} will
show that $V(\mathcal{T})=2/9$, so this strategy is optimal.
\end{example}

The probabilities in the example are inversely proportional to the rewards of the two parts,
so that both parts contribute equally to the expected reward. We show next that every
partition admits an optimal strategy of this form, possibly after some parts are excluded.

\subsection{Optimal strategies for a fixed partition}\label{sec:fixed}

Fix a partition of $Q$ into connected sets. The payoff then depends only on the part that
the attacker chooses, the part that contains the trap and the rewards of the parts. The two
players thus face the special case of the box game of Lidbetter and Lin~\cite{LL20} in which
the defender traps one box and the attacker opens exactly one. The boxes are the parts of
positive reward, and opening a box earns its reward unless it holds the trap. We call the
probability of a part times its reward the \emph{contribution} of that part. It is what
the part adds to the expected reward before the trap is taken into account.

As Lidbetter and Lin~\cite[Section~4.3, equation~(2)]{LL26}
explain for the box game, it suffices to decide how many of the most valuable parts
to keep and to equalize their contributions.

\begin{lemma}[Fixed partitions]\label{lem:partition}
Fix a partition of $Q$ into connected sets, and label its parts of positive reward
$S_1,\ldots,S_m$ so that $v_1\ge\dots\ge v_m$, where $v_i=\nu(S_i)$. If $m=1$, the best
guarantee on this partition is zero. If $m\ge2$, the attack that ignores $S_{k+1},\ldots,S_m$
and chooses $S_i$, $i\le k$, with probability proportional to $1/v_i$ guarantees
\[
 B_k=\frac{k-1}{\sum_{i=1}^k 1/v_i},\qquad k=2,\ldots,m.
\]
The best guarantee on this partition is $B=\max_{2\le k\le m}B_k$. The defender holds
every part to at most $B$ by trapping $S_i$ with probability $1-B/v_i$ whenever $v_i>B$.
\end{lemma}
\begin{proof}
Parts of zero reward earn nothing, so both players may ignore them. If $m=1$, the defender
traps $S_1$. Let $m\ge2$. Under the attack with parameter $k$, each chosen part contributes
$1/(1/v_1+\dots+1/v_k)$. A trap in a chosen part removes one contribution and a trap
elsewhere removes none, so the attack guarantees $B_k$.

For the defense, let $q_i=1-B/v_i$. A part with $q_i>0$ earns $v_i(1-q_i)=B$, and any
other part earns $v_i\le B$ even when left untrapped. It remains to show that the positive
$q_i$ sum to one. Since $B\ge B_j$ for every $j\ge2$,
\[
 \sum_{i=1}^j q_i=j-B\sum_{i=1}^j 1/v_i\le 1,\qquad j=1,\ldots,m,
\]
with equality whenever $B_j=B$. As the $q_i$ are nonincreasing in $i$, the largest partial
sum is the sum of the positive $q_i$, which is therefore one.
\end{proof}

\begin{excont}{ex:tree}
Consider a different partition of $\mathcal{T}$. Keep the four pieces of lengths
$6$, $5$, $5$ and $2$ separate, assigning $x^*$ to the shortest piece.
By Lemma~\ref{lem:partition}, the guarantees in units of $1/18$ are
\[
 B_2=\frac{30}{11},\qquad B_3=\frac{60}{17},\qquad B_4=\frac{45}{16}.
\]
Thus the attacker does best on this partition by leaving out the shortest piece.
Even so, the guarantee of $60/17$ units falls short of the $4$ units obtained
with the original two-part partition.
\end{excont}

For two parts with rewards $s$ and $1-s$, we have $k=2$ and the lemma gives $B=s(1-s)$.
Hence, if a connected set $S$ with $\nu(S)=s$ has a connected complement, then
\[
 V\ge\Vp\ge s(1-s).
\]
The lower bound is largest when $s=1/2$. In that case it also gives the value of the game.

\begin{lemma}[Quarter bound]\label{lem:quarter}
For every reward measure $\nu$ on a network $Q$ with $\nu(Q)=1$, we have
\[
 \Vp\le V\le 1/4.
\]
If $Q$ admits a partition into two connected sets of equal reward, then $\Vp=V=1/4$.
\end{lemma}
\begin{proof}
The argument of Lidbetter and Lin~\cite[Lemma~1]{LL26} extends directly to arbitrary
reward measures. If the defender draws the trap location from $\nu$, every connected
set $S$ earns an expected payoff of $\nu(S)(1-\nu(S))\le1/4$.
If $Q$ splits into two connected sets of equal reward, the attacker chooses each with
probability $1/2$. Wherever the trap lies, the attacker chooses the untrapped set
with probability $1/2$ and earns $\tfrac12\cdot\tfrac12=1/4$ in expectation.
\end{proof}

\subsection{Fractional partitions}\label{sec:fractional}

Under the attack of Lemma~\ref{lem:partition}, the chosen parts have equal contributions,
and a trap removes at most one contribution because the parts are disjoint.
We now extend this idea to connected sets that may overlap. The requirement is that the
total weight of the sets containing a point be the same at every point.

Consider a finite nonempty family of connected sets of positive reward. Assign each
set $S$ in the family a \emph{weight} $x_S>0$ and write $x=(x_S)$. The \emph{load}
of $x$ at a point $z$ is the sum of the weights of the sets containing $z$.
We call $x$ a \emph{fractional partition} if its load is one everywhere, that is,
$\sum_{S\ni z}x_S=1$ at every point $z\in Q$. A fractional partition is \emph{integral} if
$x_S=1$ for every set $S$ in the family. An \emph{integral partition} thus consists of
pairwise disjoint connected sets of positive reward whose union is $Q$.

Given weights $x$, choose each set $S$ with probability proportional to $x_S/\nu(S)$.
The normalizing constant $D(x)$ and the resulting probabilities are
\[
 D(x)=\sum_S\frac{x_S}{\nu(S)},\qquad p_S=\frac{x_S}{\nu(S)D(x)} .
\]
Before accounting for the trap, the expected reward is
$\sum_S p_S\nu(S)=(\sum_S x_S)/D(x)$. If $x$ is a fractional partition, a trap at
any point $z$ removes
\[
 \sum_{S\ni z}p_S\,\nu(S)=\frac{1}{D(x)}\sum_{S\ni z}x_S=\frac{1}{D(x)} .
\]
Subtracting this loss gives the same expected reward against every trap,
\[
 F(x)=\frac{\sum_S x_S}{D(x)}-\frac{1}{D(x)}=\frac{\sum_S x_S-1}{D(x)} .
\]
We use the same formula to define $F(x)$ for arbitrary positive weights $x$.

For an integral partition, the attack uses all parts, with probabilities inversely
proportional to their rewards.
By Lemma~\ref{lem:partition} an optimal attack on that partition may instead leave out some
parts. Proposition~\ref{prop:fractional} below shows that nothing is lost once we optimize
over all partitions, because the parts left out can be absorbed into the others. It also
shows that fractional partitions recover the value of the game, as a supremum that a
network need not attain (Section~\ref{sec:triangle}).

Given a finite family of connected sets, mark all nodes of $Q$ and all boundary points of
the sets. These marks form a finite \emph{grid} by \eqref{eq:arcwise}. A \emph{cell} is the
open segment between consecutive marks on an arc. The cells and the marked points, each
taken as a singleton, partition $Q$ into \emph{elements}. Each set in the family is a union
of elements. For example, identify the arc $x^{*}u$ in Figure~\ref{fig:tree} with $[0,1]$.
The sets $[0,0.6]$ and $[0.4,1]$ share exactly three elements, $\{0.4\}$, $(0.4,0.6)$
and $\{0.6\}$.

The \emph{incidence graph} has one vertex per element and joins each cell to its endpoints.
Each vertex inherits the reward of its element. A union of elements is connected if and
only if the corresponding vertices induce a connected subgraph (Section~\ref{app:value}).
If $Q$ is a tree, so is its incidence graph.

The \emph{graph game} is the discrete counterpart of the network game. It is played on a
finite connected graph with nonnegative vertex rewards of positive total. The defender
traps a vertex instead of a point, and the attacker chooses a set of vertices that induces
a connected subgraph instead of a connected set of points. Each player thus has finitely
many pure strategies. This is the hypergraph game of Lidbetter and Lin~\cite{LL20} with
one trap and the connected vertex sets as hyperedges. All definitions above carry over
with vertices in place of points.

\begin{proposition}[Fractional partitions]\label{prop:fractional}
Let $x$ range over the fractional partitions. On every network with a reward measure, and
in every graph game,
\[
 V=\sup_x F(x),\qquad
 \Vp=\sup_{x\ \mathrm{integral}} F(x).
\]
In a graph game both suprema are attained.
\end{proposition}
\begin{proof}
By the computation above, every fractional partition $x$ yields an attack that guarantees
$F(x)$, and this attack is a partition strategy if $x$ is integral. Hence
$V\ge\sup_xF(x)$ and $\Vp\ge\sup_{x\ \mathrm{integral}}F(x)$. Weight one on the single
set $Q$ gives $F=0$, so both suprema are nonnegative. For the reverse inequalities it
therefore suffices to turn every attack with a guarantee $g>0$ into a fractional partition
$x$ with $F(x)\ge g$, integral if the attack is a partition strategy. We may take the
attack finite: on a network by Proposition~\ref{prop:value}(a), and in a graph game
because every attack is finite.

Dropping the sets of zero reward and rescaling the remaining probabilities to sum to one
does not lower the guarantee. We may thus assume that every set $S$ of the attack has
positive reward and positive probability $p_S$. A trap at $z$ removes the contributions
$p_S\nu(S)$ of the sets that contain $z$. If $L$ is the largest such loss, then
\[
 L=\max_{z}\sum_{S\ni z}p_S\nu(S)>0,\qquad
 \text{the guarantee is}\ \ \sum_Sp_S\nu(S)-L\ \ge g .
\]
Put $x_S=p_S\nu(S)/L$. Then $D(x)=\sum_Sp_S/L=1/L$ and $\sum_Sx_S=\sum_Sp_S\nu(S)/L$, so
$F(x)$ equals the guarantee and $F(x)\ge g$. The load of $x$ at $z$ is the loss at $z$
divided by $L$. It is at most one everywhere and equals one somewhere, but $x$ need not
be a fractional partition.

We now enlarge sets until the load is one everywhere, without lowering $F$. On a network
we work on the incidence graph of the sets of the attack. The load is constant on each
element, so it is a function on the vertices. Suppose that some vertex has load below one.
Since some vertex has load one and the graph is connected, there are adjacent vertices $i$
and $j$ with loads $1$ and $1-h<1$. The sets that contain both have total weight at most
$1-h$, so the sets that contain $i$ but not $j$ have total weight at least $h$. Select sets
of total weight $h$ among the latter, splitting the weight of one set between the set and
its extension if necessary. Add $j$ to each selected set, and merge equal sets by adding
their weights. The new sets are connected because $j$ is adjacent to $i$. The step has
three effects. (i)~The load changes only at $j$, where it rises to one. (ii)~The total
weight is unchanged, and it is at least one because the load at $i$ is one. So the
numerator of $F$ is unchanged and nonnegative. (iii)~No reward decreases, so $D$ does not
increase. By (ii) and (iii), $F$ does not decrease. By (i), each step adds a vertex of
load one, so after finitely many steps $x$ is a fractional partition with $F(x)\ge g$.
This proves $V\le\sup_xF(x)$.

Let the attack be a partition strategy. By Lemma~\ref{lem:partition}, replacing it by the
best attack on its partition does not lower $g$. As $g>0$, this attack chooses $k\ge2$
parts with probabilities inversely proportional to their rewards. These parts have equal
contributions $p_S\nu(S)$. They are disjoint, so a trap in a chosen part removes exactly
one contribution, and $L$ equals it. Each chosen part therefore has weight one, and every
load is one or zero. In each step of the extension, $h=1$ and the only set containing $i$
is the part of $i$. This part is selected whole and receives the uncovered vertex $j$.
So no weight is split, the sets stay disjoint, and the extension ends with an integral
partition. This proves $\Vp\le\sup_{x\ \mathrm{integral}}F(x)$.

A graph game has finitely many connected vertex sets of positive reward. The weights
$x\ge0$ on them with load one at every vertex form a polytope. It is compact, since a
weight never exceeds the load at a vertex of its set. On it the total weight is at least
one, so $D$ is positive and $F$ is continuous. Hence $F$ attains its maximum there, and
dropping the sets of weight zero gives a fractional partition with the same $F$. The second
supremum is a maximum over finitely many partitions.
\end{proof}

\begin{remark}[Disjoint sets on trees]\label{rem:packing}
On a tree with any reward measure, fractional partitions give no more than integral ones,
so $V=\Vp$. To see this, apply the subtree packing theorem of B\'ar\'any, Edmonds and
Wolsey \cite[Theorem~2]{BEW86} to the incidence tree of a fractional partition $x$. It shows
that $x$ is a convex combination of families of pairwise disjoint sets. Each family with
positive coefficient covers every vertex, because its load is at most one everywhere and
the average load is one. Each such family is therefore an integral partition.
The numerator and the denominator of $F$ are affine in $x$, so $F(x)$ is a weighted average
of the values of $F$ on these families, with weights proportional to the mixing
coefficients times the respective denominators. Hence $F(x)$ is at most the largest of
these values, and Proposition~\ref{prop:fractional} gives $V=\Vp$. This argument identifies
neither an optimal partition nor an optimal defense. Theorem~\ref{thm:tree} provides both.
\end{remark}

\subsection{Centroid partitions on trees}\label{sec:centroid}

Let $Q$ be a tree with length rewards. Removing a point $x$ leaves one connected
\emph{piece} for each arc at $x$ if $x$ is a node, and two pieces if $x$ lies inside an arc.
Let $h(x)$ be the length of the longest piece. The \emph{centroid} $x^{*}$ is the point that
minimizes $h$. It is unique, and $h(x^{*})\le 1/2$ \cite[Lemma~3]{LL26}. If $h(x^{*})=1/2$,
the longest piece and its complement are two connected sets of length $1/2$, so $V(Q)=1/4$
by Lemma~\ref{lem:quarter}. We therefore assume in this subsection that $h(x^{*})<1/2$.

We call the pieces of $Q\setminus\{x^{*}\}$ the \emph{components} $C_{1},\dots,C_{n}$ and
number them by decreasing length $a_{j}=\lambda(C_{j})$, so that
\[
a_{1}\ge a_{2}\ge\dots\ge a_{n}>0,\qquad a_{1}=h(x^{*})<\tfrac12,\qquad \textstyle\sum_{j}a_{j}=1 .
\]
There are $n\ge3$ components, because with one or two components the longest would have
length at least $1/2$.

A \emph{centroid partition}~\cite{LL26} keeps some components separate and merges the others
with the centroid. For a nonempty proper subset $J$ of $[n]=\{1,\dots,n\}$, its parts are
the components $C_j$ with $j\in J$ and one further connected part, which contains the
centroid and has length $c_J=1-\sum_{i\in J}a_i$. Choosing among these $|J|+1$ parts with
probabilities inversely proportional to their lengths guarantees
$|J|/(\sum_{i\in J}1/a_i+1/c_J)$, as in Section~\ref{sec:fractional}. For a given number $j$
of separate components, it suffices to keep the $j$ longest ones
separate~\cite[Lemma~4]{LL26}. The best guarantee of this form is therefore
\begin{equation}\label{eq:W}
 W=\max_{1\le j<n}\frac{j}{\sum_{i\le j}1/a_i+1/(1-\sum_{i\le j}a_i)} .
\end{equation}

\begin{excont}{ex:tree}
The node $x^{*}$ is the centroid of $\mathcal{T}$. Its components have $6$, $5$, $5$ and
$2$ units of $1/18$, and the three candidates in \eqref{eq:W} are as follows.
\begin{center}
\begin{tabular}{@{}cll@{}}
\toprule
$j$ & Lengths of the parts & Guarantee\\
\midrule
$1$ & $6,\ 12$ & $4$\\
$2$ & $6,\ 5,\ 7$ & $420/107\approx3.93$\\
$3$ & $6,\ 5,\ 5,\ 2$ & $45/16\approx2.81$\\
\bottomrule
\end{tabular}
\end{center}
Hence $W=4/18=2/9$, attained by the strategy of the first part of this example. For $j=3$
the attack uses all four parts, although the best attack on this partition leaves out the
part of $2$ units, as we saw after Lemma~\ref{lem:partition}. Absorbing that part into a
part of $5$ units, as in the proof of Proposition~\ref{prop:fractional}, gives the candidate
$j=2$, which guarantees more than either attack.
\end{excont}

By construction, $W\le\Vp\le V$. Lidbetter and Lin~\cite{LL26} conjecture that $W=V$ whenever
$h(x^{*})<1/2$. Together with the case $h(x^{*})=1/2$, this would make a centroid partition
optimal on every tree with length rewards. The next section proves the conjecture and
extends the result to arbitrary reward measures.

\section{Trees: the value and optimal strategies}\label{sec:tree}

We now show that a centroid partition is optimal on every tree, for an arbitrary reward
measure. Section~\ref{sec:nu} states the result, Section~\ref{sec:defense} constructs the
defense, and Sections~\ref{sec:reduction} and~\ref{sec:proof} prove that it is optimal.

\subsection{Reward measures and the result}\label{sec:nu}

Let $Q$ be a tree with a reward measure $\nu$ of total mass one. A point $x^{*}$ of $Q$ is a
\emph{$\nu$-centroid} if every piece of $Q\setminus\{x^{*}\}$ has reward at most $1/2$. For
$\nu=\lambda$ this is the centroid of Section~\ref{sec:centroid}. A general reward measure
may have several $\nu$-centroids. For example, if the tree is a single arc with reward $1/2$
at each endpoint, every point of the arc is a $\nu$-centroid.

\begin{lemma}[Existence of a centroid]\label{lem:centroid}
Every tree with a reward measure $\nu$ has a $\nu$-centroid.
\end{lemma}
\begin{proof}
Let $d$ denote path distance, and let $G(x)=\int_Q d(x,z)\,d\nu(z)$ be the average distance
from $x$ to the reward. Since $|d(x,z)-d(x',z)|\le d(x,x')$ and $\nu(Q)=1$, the function $G$
is continuous, so it attains its minimum on the compact set $Q$ at some point $x$. We show
that $x$ is a $\nu$-centroid.

Let $C$ be a piece of $Q\setminus\{x\}$. For a small $\varepsilon>0$, let $x_\varepsilon$ be
the point at distance $\varepsilon$ from $x$ on the arc that leads from $x$ into $C$, and
let $I_\varepsilon$ be the open segment between $x$ and $x_\varepsilon$. Moving from $x$ to
$x_\varepsilon$ changes the distance to a point $z$ as follows. If $z\notin C$, the distance
grows by $\varepsilon$. If $z\in C\setminus I_\varepsilon$, it falls by $\varepsilon$,
because the path from $x$ to $z$ passes through $x_\varepsilon$. If $z\in I_\varepsilon$, it
changes by less than $\varepsilon$. Integrating over $z$ gives
\[
 0\le G(x_\varepsilon)-G(x)
 \le\varepsilon\bigl(1-\nu(C)\bigr)-\varepsilon\bigl(\nu(C)-\nu(I_\varepsilon)\bigr)
    +\varepsilon\,\nu(I_\varepsilon)
 =\varepsilon\bigl(1-2\nu(C)+2\nu(I_\varepsilon)\bigr),
\]
where the first inequality holds because $x$ minimizes $G$. Hence
$\nu(C)\le1/2+\nu(I_\varepsilon)$. As $\varepsilon\to0$, the segments $I_\varepsilon$
decrease to the empty set, so $\nu(I_\varepsilon)\to0$ and $\nu(C)\le1/2$.
\end{proof}

Fix a $\nu$-centroid $x^{*}$, and insert a node there if it lies inside an arc. As in
Section~\ref{sec:centroid}, the \emph{components}
$C_{1},\dots,C_{n}$ are the pieces of $Q\setminus\{x^{*}\}$, numbered by decreasing reward
$a_{j}=\nu(C_{j})$. With $r_{0}=\nu(\{x^{*}\})$ denoting the reward of the centroid itself,
\[
a_{1}\ge a_{2}\ge\dots\ge a_{n}\ge0,\qquad a_{1}\le\tfrac12,\qquad r_{0}+a_{1}+\dots+a_{n}=1 .
\]
Unlike in Section~\ref{sec:centroid}, the centroid may carry reward, components may have zero
reward, and $a_{1}=1/2$ is allowed.

Centroid partitions extend to this setting. For a set of indices $J\subseteq[n]$, the components $C_{j}$
with $j\in J$ are separate parts, and one further part consists of the centroid and the
components outside $J$. This part is connected and has reward $c_{J}=1-\sum_{j\in J}a_{j}$.
We call $J$ \emph{admissible} if it is not empty and all $|J|+1$ parts have positive reward,
that is, $a_{j}>0$ for every $j\in J$ and $c_{J}>0$. The parts then form an integral
partition. As in Section~\ref{sec:fractional}, choosing among them with probabilities
inversely proportional to their rewards guarantees
\begin{equation}\label{eq:Wnu}
\beta_{J}=\frac{|J|}{\sum_{j\in J}\frac{1}{a_{j}}+\frac{1}{c_{J}}},\qquad\text{and we define}\qquad
W=\max\{\beta_{J}:\ J\text{ admissible}\},
\end{equation}
with $W=0$ if no set is admissible. Thus $V\ge\Vp\ge W$. For length rewards with $a_1<1/2$,
the admissible sets are the nonempty proper subsets of $[n]$, and $W$ is the number
in~\eqref{eq:W}.

The next lemma collects the properties of $W$ that we need. Part~(c) restates
$\beta_{J}\le W$ in the form used in Section~\ref{sec:proof}, where $1-W/a_{j}$ is the
probability that the defender assigns to $C_{j}$.

\begin{lemma}[Properties of $W$]\label{lem:W}
\begin{enumerate}[label=\textup{(\alph*)},leftmargin=*]
\item For every $j$, we have $W\ge a_{j}(1-a_{j})\ge a_{j}/2$. Hence $a_{j}\le2W$ for
every $j$, and $W=0$ if and only if $a_{1}=0$, that is, all reward lies at $x^{*}$.
\item If $J$ is admissible and $|J|=j$, then $[j]=\{1,\dots,j\}$ is admissible and
$\beta_{[j]}\ge\beta_{J}$. Hence it suffices to keep the most valuable components separate:
$W=\max_{j}\beta_{[j]}$, where the maximum is over the numbers $j$ with $a_{j}>0$ and
$a_{1}+\dots+a_{j}<1$, and is read as $0$ if there is no such $j$.
\item For every set $J\subseteq[n]$ with $a_{j}>0$ for all $j\in J$,
\[
c_{J}\sum_{j\in J}\Bigl(1-\frac{W}{a_{j}}\Bigr)\le W .
\]
\end{enumerate}
\end{lemma}
\begin{proof}
(a) If $a_{j}>0$, the set $J=\{j\}$ is admissible, since $c_{J}=1-a_{j}\ge1/2$, and
$\beta_{J}=a_{j}(1-a_{j})$. The second inequality holds because $a_{j}\le1/2$. If $a_{1}=0$,
no set is admissible and $W=0$. Otherwise $W\ge a_{1}(1-a_{1})>0$.

(b) Let $J$ be admissible with $|J|=j$ and $J\ne[j]$. Then there are indices $i<i'$ with $i\notin J$ and
$i'\in J$. Write $b=a_{i}$ and $a=a_{i'}$, so that $b\ge a>0$, and replace $i'$ by $i$ in
$J$. The reward of the part that contains the centroid changes from $c=c_{J}$ to $c'=c-b+a$.
Here $c\ge b$, because this part contained $C_{i}$, and hence $c'\ge a>0$. The new set is
therefore admissible, and the exchange changes the denominator of $\beta_{J}$ by
\[
\frac1b+\frac1{c'}-\frac1a-\frac1c
=(b-a)\left(\frac1{cc'}-\frac1{ab}\right)\le0 ,
\]
since $cc'\ge ab$. Hence the guarantee does not decrease. Each exchange lowers the sum of the
indices in $J$, so finitely many exchanges turn $J$ into $[j]$. Finally, $[j]$ is admissible
if and only if $a_{j}>0$ and $a_{1}+\dots+a_{j}<1$.

(c) If $J$ is admissible, the inequality is $\beta_{J}\le W$, multiplied by $c_{J}$ and by
the denominator of $\beta_{J}$ and rearranged. Otherwise $J=\varnothing$ or $c_{J}=0$, and
the left side is zero.
\end{proof}

\begin{theorem}[The value on trees]\label{thm:tree}
Let $Q$ be a tree with a reward measure $\nu$, $\nu(Q)=1$, and let $x^{*}$ be a $\nu$-centroid with
component rewards $a_{1}\ge\dots\ge a_{n}$. Then
\[
V(Q,\nu)=W=\max_{j}\ \frac{j}{\sum_{i\le j}\frac{1}{a_{i}}+\frac{1}{1-a_{1}-\dots-a_{j}}},
\]
with the maximum as in Lemma~\ref{lem:W}\textup{(b)}. If $W>0$ and $j$ attains the maximum, an optimal
strategy for the attacker is to choose one of the sets $C_{1},\dots,C_{j}$ and
$Q\setminus(C_{1}\cup\dots\cup C_{j})$ with probabilities inversely proportional to their rewards, and an
optimal strategy for the defender is the measure $\mu$ of Definition~\ref{def:mu}. If $W=0$, it is
optimal for the defender to hide the trap at $x^{*}$.
\end{theorem}

The value thus depends only on the rewards of the components, and not on their shape or on
how the reward is distributed within them. The defender's strategy depends on both. If there
are several $\nu$-centroids, the formula gives the same number at each of them, because the
game has one value.

\begin{corollary}[Optimal centroid partitions for length rewards]\label{cor:lengths}
On every tree with length rewards, a centroid partition of Lidbetter and Lin~\cite{LL26}
is optimal. If $a_1<1/2$, the value is $W$ in \eqref{eq:W}. If $a_1=1/2$, it is $1/4$.
\end{corollary}
\begin{proof}
For length rewards, $r_0=0$ and every component has positive length. The maximum in
Theorem~\ref{thm:tree} is then over $j=1,\ldots,n-1$, which gives \eqref{eq:W} when
$a_1<1/2$. If $a_1=1/2$, keeping the longest component separate gives two connected sets of
length $1/2$, and this partition is optimal by Lemma~\ref{lem:quarter}.
\end{proof}

For the tree $\mathcal{T}$ of Example~\ref{ex:tree}, the corollary gives $V(\mathcal{T})=W=2/9$. Adding
six units of reward at the centroid changes the optimal number of parts from two to three
(Section~\ref{ec:example} of the electronic companion).

\subsection{The defender's strategy}\label{sec:defense}

Let $W>0$. A connected set of reward $t>0$ earns $t$ times the probability that it avoids
the trap. Hence the defender holds it to $W$ if and only if the set has probability at least
\[
 g(t)=1-\frac Wt .
\]
The defender assigns to each component $C_{j}$ with $a_{j}>W$ the probability
$P_{j}=g(a_{j})$ that it needs. The other components need no protection and receive
$P_{j}=0$. The remaining probability $p_{0}=1-\sum_{j}P_{j}$ is placed at the centroid.

To describe how $P_{j}$ is distributed within $C_{j}$, we view the tree from the centroid.
For a point $y\ne x^{*}$, let $D(y)$ be the set of points $z$ such that the path from
$x^{*}$ to $z$ passes through $y$. This is the part of the tree \emph{beyond} $y$, including
$y$ itself. A \emph{branch} at $y$ is one of the pieces of $D(y)\setminus\{y\}$. A point
inside an arc has one branch, a node where $m+1$ arcs meet has $m$ branches, and a
\emph{leaf}, where $m=0$, has none. The branches at $x^{*}$ are the components
$C_{1},\dots,C_{n}$.

In a component $C_{j}$ with $a_{j}>W$, the defense gives every set $D(y)$ and every branch
a probability $f_{j}(t)$ that depends only on its reward $t$. We impose three requirements
on the function $f_{j}$. First, the whole component receives $f_{j}(a_{j})=P_{j}$. Second,
each of these sets is protected, that is, \mbox{$f_{j}\ge g$}. Third, the branches at a point $y$
together receive no more than $D(y)$, which holds if $f_{j}$ is nondecreasing and
\emph{superadditive}, that is, $f_{j}(s+t)\ge f_{j}(s)+f_{j}(t)$ for $s,t\ge0$. Since $g$ is
concave, its tangent at $a_{j}$ lies above it, and the positive part of this tangent meets
all three requirements. We write $u^{+}=\max\{u,0\}$. The tangent has slope $k_{j}$ and
vanishes at $l_{j}$, where
\[
k_j=g'(a_j)=\frac W{a_j^2},\qquad
l_j=a_j-\frac{P_j}{k_j}=\frac{a_j(2W-a_j)}{W},
\qquad\text{and we define}\qquad f_j(t)=k_j\pos{t-l_j}.
\]
Thus a set whose reward is at most the \emph{threshold} $l_{j}$ receives nothing, and each
unit of reward above the threshold adds the probability $k_{j}$. For $a_j\le W$ we set
$f_j\equiv0$.

\begin{lemma}[Properties of $f_{j}$]\label{lem:f}
Let $a_{j}>W$.
\begin{enumerate}[label=\textup{(\alph*)},leftmargin=*]
\item $0\le l_{j}<a_{j}$ and $f_{j}(a_{j})=P_{j}$. The function $f_{j}$ is nondecreasing and convex with
$f_{j}(0)=0$, hence superadditive.
\item $0<P_{j}\le a_{j}$. Hence $p_{0}\ge r_{0}\ge0$.
\item \textup{(Tangent bound.)} $f_{j}(t)\ge1-W/t$ for every $t>0$.
\item $k_{j}\ge W/a_{1}^{2}\ge(1-a_{1})/a_{1}\ge1$.
\end{enumerate}
\end{lemma}
\begin{proof}
(a) By Lemma~\ref{lem:W}(a), $a_{j}\le2W$, which gives $l_{j}\ge0$, and $a_{j}>W$ gives
$l_{j}<a_{j}$. By the definition of $l_{j}$, $f_{j}(a_{j})=k_{j}(a_{j}-l_{j})=P_{j}$. The
function $f_{j}$ is the positive part of an increasing linear function, so it is
nondecreasing and convex, and $f_{j}(0)=0$ because $l_{j}\ge0$. Convexity and $f_{j}(0)=0$
give $f_{j}(s)\le\frac{s}{s+t}f_{j}(s+t)$ for $s,t\ge0$ with $s+t>0$. Adding the same
inequality with $s$ and $t$ interchanged proves superadditivity.

(b) We have $P_{j}>0$ because $a_{j}>W$, and $P_{j}=1-W/a_{j}\le a_{j}$ because
$W\ge a_{j}(1-a_{j})$ by Lemma~\ref{lem:W}(a). Summing over all components, including those
with $P_{j}=0$, gives $\sum_{j}P_{j}\le\sum_{j}a_{j}=1-r_{0}$, that is, $p_{0}\ge r_{0}$.

(c) For every $t>0$, $f_{j}(t)$ is at least the tangent $P_{j}+k_{j}(t-a_{j})$, and the
tangent of the concave function $g$ lies above $g$.

(d) The first inequality holds because $a_{j}\le a_{1}$, the second because
$W\ge a_{1}(1-a_{1})$ by Lemma~\ref{lem:W}(a), and the third because $a_{1}\le1/2$.
\end{proof}

The following definition specifies the point masses and the distribution along the arcs
that give every set $D(y)$ and every branch in a component with $a_{j}>W$ the probability
$f_{j}$ of its reward. Lemma~\ref{lem:mu} verifies this property.

\begin{definition}[The defense $\mu$]\label{def:mu}
Let $W>0$. The measure $\mu$ puts the point mass $p_{0}$ at $x^{*}$ and no mass in the components with
$a_{j}\le W$. In a component $C_{j}$ with $a_{j}>W$ it is given by two rules.
\begin{itemize}[leftmargin=*]
\item[(M1)] A node $y$ of $C_{j}$ with branches $R_{1},\dots,R_{m}$, $m\ge0$, carries the point mass
\[
f_{j}\bigl(\nu(D(y))\bigr)-\sum_{c=1}^{m}f_{j}\bigl(\nu(R_{c})\bigr),\qquad\text{where }
\nu(D(y))=\nu(\{y\})+\sum_{c=1}^{m}\nu(R_{c}).
\]
\item[(M2)] Let $e$ be an arc of $C_{j}\cup\{x^{*}\}$, taken without its two ends, and let $L$ be its
length. For $0<s<L$ let $y(s)$ be the point of $e$ at distance $s$ from the end of $e$ nearer to $x^{*}$,
and let $T(s)=\nu\bigl(D(y(s))\setminus\{y(s)\}\bigr)$ be the reward strictly beyond $y(s)$. On $e$, $\mu$ is
the measure with
\[
\mu\bigl(\{y(r):\ s<r\le t\}\bigr)=f_{j}(T(s))-f_{j}(T(t))\qquad\text{for }0<s<t<L .
\]
\end{itemize}
\end{definition}

Rule (M2) defines a measure. The function $T$ is nonincreasing, and it is right-continuous
because $\nu$ is continuous from below. Hence $-f_j\circ T$ is nondecreasing and
right-continuous, and it defines a finite Lebesgue--Stieltjes measure on the open arc.
The point mass of this measure at $y(t)$ is $f_j(T(t)+\nu(\{y(t)\}))-f_j(T(t))$, which is
rule (M1) for a node with one branch. Inserting a node inside an arc therefore leaves $\mu$
unchanged.

For length rewards the two rules take a simple form. In a component with $a_{j}>W$, a point
inside an arc carries the density $k_{j}$ with respect to length if the length beyond it exceeds
the threshold $l_{j}$, and no density otherwise. A node with branches of lengths
$b_{1},\dots,b_{m}$ carries the point mass $f_j(b_{1}+\dots+b_{m})-\sum_c f_j(b_{c})$.
On a star whose center is the centroid, each arm with $a_j>W$ carries the uniform density
$W/a_j^2$ on the segment of length $a_j-l_j=a_j(a_j-W)/W$ adjacent to the center.
The remaining arms carry no probability.

\begin{lemma}[Probabilities under $\mu$]\label{lem:mu}
The point masses in Definition~\ref{def:mu} are nonnegative. Let $a_{j}>W$. For every $y\in C_{j}$,
$\mu(D(y))=f_{j}(\nu(D(y)))$, and every branch $R$ at a point of $C_{j}$ satisfies $\mu(R)=f_{j}(\nu(R))$.
Moreover $\mu(C_{j})=P_{j}$, so $\mu$ is a probability measure.
\end{lemma}
\begin{proof}
The point mass in (M1) is nonnegative because $f_{j}$ is nondecreasing and superadditive:
$f_{j}(\nu(D(y)))\ge f_{j}(\sum_{c}\nu(R_{c}))\ge\sum_{c}f_{j}(\nu(R_{c}))$.

We prove the two identities by induction from the leaves toward $x^{*}$. First, let $y$ be a
node of $C_{j}$ and suppose that $\mu(R_{c})=f_{j}(\nu(R_{c}))$ for each branch $R_{c}$ at
$y$. The set $D(y)$ consists of $y$ and these branches, so adding the point mass of (M1) to
the probabilities of the branches gives $\mu(D(y))=f_{j}(\nu(D(y)))$. For a leaf there are
no branches, and (M1) gives the identity directly.

Second, let $R$ be a branch at a node or at $x^{*}$. Let $e$ be the arc of $R$ at that
point, taken without its ends, and let $z$ be the node at its far end, so that $R$ is the
disjoint union of $e$ and $D(z)$. In (M2), $T(s)$ increases to $\nu(R)$ as $s\to0$ and
$T(t)$ decreases to $\nu(D(z))$ as $t\to L$. Since $f_{j}$ is continuous, these limits give
\[
\mu(e)=f_j(\nu(R))-f_j(\nu(D(z))).
\]
If $\mu(D(z))=f_{j}(\nu(D(z)))$, adding it gives $\mu(R)=f_{j}(\nu(R))$.

Alternating the two steps proves both identities at all nodes of $C_{j}$ and ends with the
branch $C_{j}$ at $x^{*}$, where $\mu(C_j)=f_j(a_j)=P_j$. For a point inside an arc, insert
a node there. Finally, the total mass is $p_0+\sum_j P_j=1$.
\end{proof}

\begin{figure}[ht]
\centering
\begin{tikzpicture}[scale=1.5,every node/.style={font=\small}]
\extreecoords
\draw[gray] (c)--(u) (u)--(tA) (u)--(tB) (c)--(e2) (c)--(e3) (c)--(e4);
\draw[line width=2.4pt] (c)--(u) node[midway,above=2pt]{$\tfrac19$};
\draw[line width=2.4pt] (u)-- ++(160:1) node[midway,above=3pt]{$\tfrac19$};
\draw[line width=2.4pt] (c)-- ++(28:1.25) node[midway,above left=0pt]{$\tfrac15$};
\draw[line width=2.4pt] (c)-- ++(-28:1.25) node[midway,below left=0pt]{$\tfrac15$};
\fill (c) circle (3.4pt) node[below left=2pt]{$\tfrac{4}{15}$};
\fill (u) circle (3.4pt) node[below right=1pt]{$\tfrac19$};
\node[above=5pt] at (c) {$x^{*}$};
\node[above=5pt] at (u) {$u$};
\end{tikzpicture}
\caption{The optimal defense $\mu$ on the tree $\mathcal{T}$ with rewards equal to lengths. Thick segments carry a
constant density and discs are point masses; the numbers are the probabilities they carry. Thin gray segments
carry no probability.}
\label{fig:defense}
\end{figure}
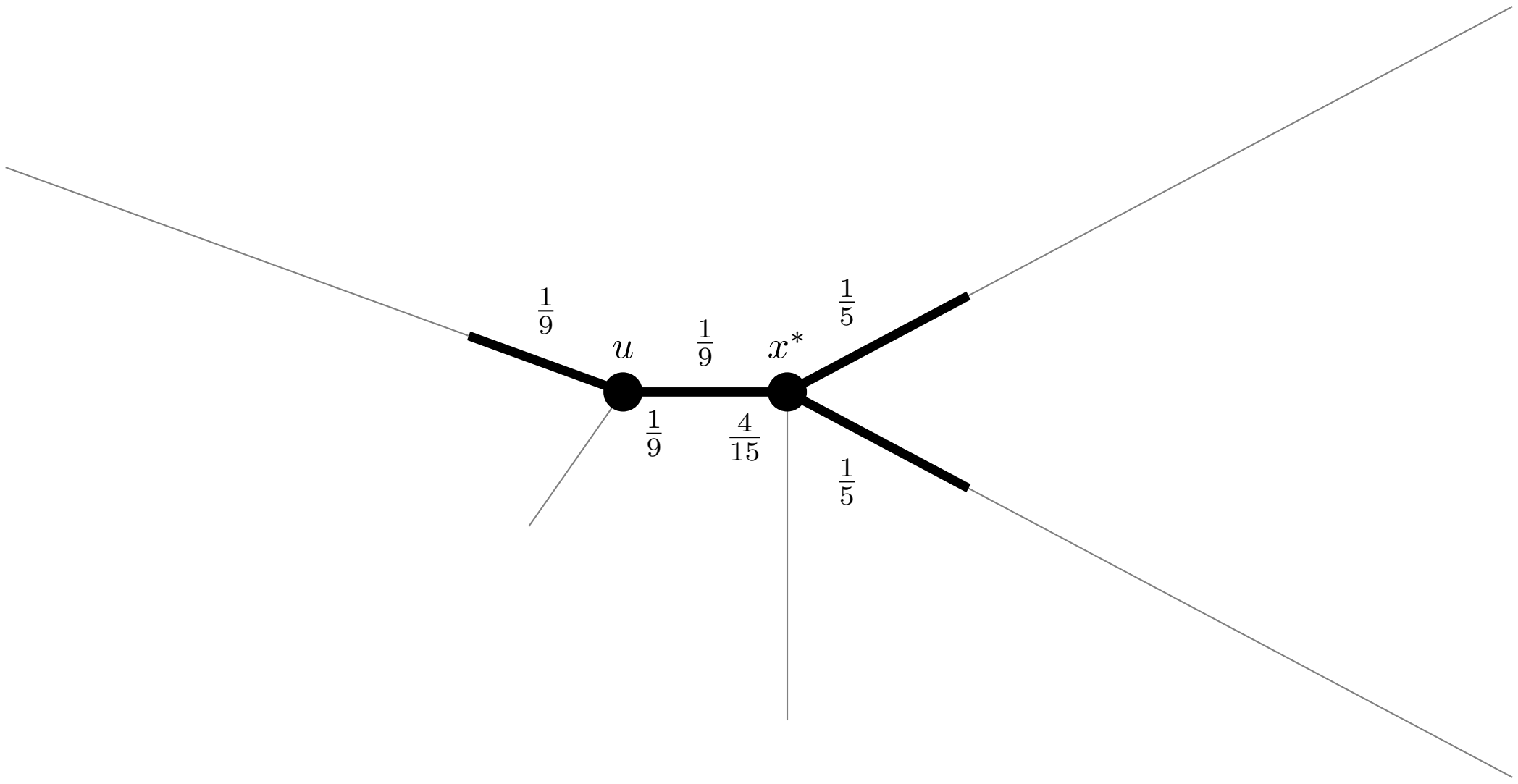

\begin{excont}{ex:tree}
Figure~\ref{fig:defense} shows $\mu$ on $\mathcal{T}$, where $W=2/9$ is $4$ units of $1/18$. The
component $C_{1}$ of $6$ units receives $P_{1}=1-4/6=1/3$. Its threshold is $l_{1}=3$ units,
and $f_1(t)=(t-3)^+/9$ with $t$ in units. At $u$ the two branches have $4$ and $1$ units.
The set $D(u)$ has $5$ units and receives $f_1(5)=2/9$, of which the branches receive only
$f_1(4)+f_1(1)=1/9$. The difference
\[
 f_1(5)-f_1(4)-f_1(1)=\tfrac29-\tfrac19-0=\tfrac19
\]
is the point mass at $u$, even though $u$ itself has zero reward. Each thick segment on the
left consists of the points of an arc with more than $3$ units beyond them and carries
another $1/9$, which gives $1/3$ on $C_1$. The shortest component is worth less than $W$ and
receives no probability. Each component of $5$ units receives $1-4/5=1/5$, and the centroid
keeps $p_{0}=1-\tfrac13-\tfrac25=\tfrac4{15}$.
\end{excont}

\subsection{The probability captured by a connected set}\label{sec:reduction}

We now turn to arbitrary connected sets. A set that avoids the centroid lies in one
component, and we bound its probability from below. For a set that contains the centroid,
we bound from above the probability that it leaves out in each component.

\begin{lemma}[Connected sets]\label{lem:reduction}
Let $S\subseteq Q$ be connected, and let $a_{j}>W$.
\begin{enumerate}[label=(\roman*),leftmargin=*]
\item If $x^{*}\notin S$ and $S\subseteq C_{j}$, then $\mu(S)\ge f_{j}(\nu(S))$.
\item If $x^{*}\in S$, then $\mu(C_{j}\setminus S)\le f_{j}\bigl(\nu(C_{j}\setminus S)\bigr)$.
\end{enumerate}
\end{lemma}

\begin{proof}
A connected set meets each arc of a tree in an interval. Mark all nodes and the endpoints of
the intervals in which $S$ meets the arcs, and root the resulting incidence tree of
Section~\ref{sec:fractional} at $x^{*}$. Each element is a marked point or an open cell, and
it lies either inside $S$ or outside $S$. The elements inside a nonempty $S$ induce a
subtree, because $S$ is connected.

For an element in $C_{j}$, we call the union of the element and its descendants its
\emph{hanging subtree}. For a marked point $y$ this is $D(y)$. For a cell it is a branch at
the endpoint of the cell nearer to $x^{*}$, or $C_{j}$ itself if this endpoint is $x^{*}$.
Treating the marked points as nodes, Lemma~\ref{lem:mu} gives $\mu(R)=f_j(\nu(R))$ for every
hanging subtree $R$. If $E$ is the union of pairwise disjoint hanging subtrees
$R_{1},\dots,R_{q}$, superadditivity gives
\[
\mu(E)=\sum_{i=1}^{q}f_{j}(\nu(R_{i}))\le f_{j}(\nu(E)).
\]

For (ii), let $x^{*}\in S$. The subtree induced by the elements inside $S$ then contains the
root. Hence, if an element of $C_{j}$ lies outside $S$, so do its descendants. The set
$C_{j}\setminus S$ is therefore the disjoint union of the hanging subtrees of those elements
outside $S$ whose parent lies inside $S$, and the bound above gives (ii).

For (i), both sides vanish if $S$ is empty. Otherwise, let $R$ be the hanging subtree of the
element of $S$ nearest the root. Then $S\subseteq R$, and as in (ii) the set
$E=R\setminus S$ is a disjoint union of hanging subtrees. Thus
\[
\mu(S)=\mu(R)-\mu(E)\ge f_j(\nu(R))-f_j(\nu(R)-\nu(S))\ge f_j(\nu(S)),
\]
where the last step uses superadditivity again.
\end{proof}

\subsection{Optimality of the defense}\label{sec:proof}

\begin{proof}[Proof of Theorem~\ref{thm:tree}]
If $W=0$, all reward lies at $x^{*}$ by Lemma~\ref{lem:W}(a), and a trap at $x^{*}$ leaves
the attacker nothing. Let $W>0$. By Lemma~\ref{lem:W}(b), the attack of the theorem is the
partition strategy of \eqref{eq:Wnu} for an admissible set $[j]$ with $\beta_{[j]}=W$, so it
guarantees $W$. It remains to show that $\nu(S)(1-\mu(S))\le W$ for every connected set $S$.
This holds if $\nu(S)\le W$, so let $\nu(S)>W$.

First, suppose that $S$ misses $x^*$. Then $S$ lies in one component $C_j$, and
$a_j\ge\nu(S)>W$. Lemmas~\ref{lem:reduction}(i) and~\ref{lem:f}(c) give
$\mu(S)\ge f_j(\nu(S))\ge1-W/\nu(S)$, as required.

Second, suppose that $x^*\in S$. Then all probability outside $S$ lies in the components. Let
$t_j=\nu(C_j\setminus S)$ be the reward that $S$ leaves out of $C_{j}$, and let
$J=\{j:f_j(t_j)>0\}$, so that $a_{j}>W$ for every $j\in J$. By
Lemma~\ref{lem:reduction}(ii), and because $\mu(C_{j})=0$ when $a_{j}\le W$,
\[
1-\mu(S)=\sum_{j}\mu(C_{j}\setminus S)\le\sum_{j\in J}f_{j}(t_{j}).
\]
We compare $S$ with the set that consists of the centroid and the components outside $J$.
This set has reward $A=c_J$, and the probability outside it is $B=\sum_{j\in J}P_j$. By
Lemma~\ref{lem:W}(c), $AB\le W$, and by Lemma~\ref{lem:f}(b), $B\le\sum_{j\in J}a_{j}=1-A$.
In addition, $S$ takes the reward $u=\sum_{j\in J}(a_j-t_j)$ from the components in $J$.
Each unit of this reward lowers the bound on $1-\mu(S)$ by at least $K=(1-a_1)/a_1$.
Indeed, $f_{j}(t_{j})=P_{j}-k_{j}(a_{j}-t_{j})$ for $j\in J$ and $k_{j}\ge K\ge1$ by
Lemma~\ref{lem:f}(d), so
\begin{equation}\label{eq:missed}
\nu(S)\le1-\sum_{j\in J}t_{j}=A+u,\qquad
1-\mu(S)\le B-\sum_{j\in J}k_j(a_j-t_j)\le B-Ku .
\end{equation}
The payoff of $S$ is therefore at most $(A+u)(B-Ku)$. We bound this product in two cases.

If $A\ge a_1$, then $B\le1-A\le1-a_{1}=Ka_{1}\le KA$, so $(A+u)(B-Ku)\le AB\le W$.

If $A\le a_1$, let $z=A+u$. Since $B\le1-A$, $K\ge1$ and $1-a_{1}=Ka_{1}$,
\[
B-Ku\le1+(K-1)A-Kz\le1+(K-1)a_1-Kz=K(2a_1-z).
\]
The payoff is therefore at most $Kz(2a_1-z)\le Ka_1^2=a_1(1-a_1)\le W$, where the last
inequality is Lemma~\ref{lem:W}(a).
\end{proof}

\begin{remark}[Relation to the solved cases of \cite{LL26}]\label{rem:ll}
Consider length rewards. For a symmetric star with $n$ odd, $W=(n^{2}-1)/(n(n^{2}+3))$ and $\mu$ has point
mass $(n^{2}-4n+3)/(n^{2}+3)$ at the center and uniform density on the first $4/(n(n^{2}-1))$ of each arc.
This is the optimal defense of \cite[Theorem~6]{LL26}. For $n$ even, $\mu$ has the same point mass
$(n-2)^{2}/(n^{2}+4)$ as the centroid strategy of \cite[Theorem~5]{LL26} but concentrates the rest within
distance $4/n^{3}$ of the center; both are optimal. For three arcs of lengths $a_{1}\ge a_{2}\ge a_{3}$ with
$a_{1}<1/2$, the center is the centroid and $W=a_{1}(1-a_{1})$, as in \cite[Theorem~7]{LL26}. On every arc of
the largest length $a_{1}$, $\mu$ agrees with the defense given there.
\end{remark}

\begin{remark}[Finite trees and computation]\label{rem:finite}
Theorem~\ref{thm:tree} also solves the graph game of Section~\ref{sec:fractional} on a finite
tree $T$ with a reward $r_{x}\ge0$ at each vertex $x$ and total reward $r>0$. If $T$ has a
single vertex, the value is $0$. Otherwise divide the rewards by $r$, which divides every
payoff by $r$. The game is then the network game on the tree $T$ with arcs of length one,
for the reward measure that puts $r_{x}/r$ at the node $x$, except that the trap is
restricted to the nodes. The restriction changes nothing, because $\mu$ puts no probability
inside the arcs, where the reward beyond a point is constant, and the attacker's sets of
Theorem~\ref{thm:tree} are given by sets of vertices. Hence the value is $r\,W$, with $W$
computed for the rewards $r_{x}/r$, and the defender's optimal probabilities are those of
rule (M1). For a tree with $N$ vertices, the value and both strategies are found in $O(N)$
operations: traversals give a centroid, its component rewards and the node probabilities,
and the selection argument of Section~\ref{ec:profile} finds the maximizing prefix without
sorting.
\end{remark}

\section{Sharp bounds for general networks}\label{sec:cycles}

We return to length rewards. A \emph{centroid} of a network $Q$ is a point whose removal
leaves every connected component, or \emph{piece}, with length at most $1/2$. A simple
cycle has no centroid, since deleting any point leaves a connected set of full length.
Even when a centroid exists, partition strategies may fail to attain the value.

\begin{example}[Three loops]\label{ex:loops}
Let $Q$ consist of three loops of length $1/3$ joined at a point $c$. The point $c$ is a
centroid, and the best partition strategy guarantees $2/9$, as on a star with three equal
arms (Proposition~\ref{prop:bestpart} below). Overlapping sets do better. Let
$X_{1},X_{2},X_{3}$ be the three loops without $c$. Cut every loop at its midpoint, let
$X_{4}$ consist of $c$, one half of every loop and the three midpoints, and let $X_{5}$
consist of $c$ and the other halves. The sets $X_4$ and $X_5$ have length $1/2$ each, and
every point lies in exactly two of the five sets. Hence weight $1/2$ on each set gives a
fractional partition, and Proposition~\ref{prop:fractional} yields
\[
V(Q)\ \ge\ \frac{5-2}{3\cdot3+2\cdot2}=\frac{3}{13}\approx0.2308\ >\ \frac29\approx0.2222 .
\]
Proposition~\ref{prop:bouquet} shows that $3/13$ is the value.
\end{example}

How large can the advantage of overlap be? The three loops give the sharp answer among
networks with a centroid. Separating their common point into three nearby nodes yields
a larger loss.

\begin{theorem}[The loss of the best partition]\label{thm:ratio}
Let $C=(10-\sqrt2)/8\approx1.0732$.
\begin{enumerate}[label=\textup{(\alph*)},leftmargin=*]
\item If $Q$ has a centroid, then $V(Q)\le\tfrac{27}{26}\Vp(Q)$, with equality for three loops of length
$1/3$ joined at one point.
\item For every network $Q$, $V(Q)\le C\,\Vp(Q)$.
\item The constant $C$ cannot be lowered. Let $Q_{\varepsilon}$ be a triangle with three arcs of length
$\varepsilon$ and a loop of length $1$ at each node, scaled to total length $1$. Then
$V(Q_{\varepsilon})/\Vp(Q_{\varepsilon})\to C$ as $\varepsilon\to0$.
\end{enumerate}
In particular $\Vp(Q)\ge\frac{8}{10-\sqrt2}\,V(Q)>0.9317\,V(Q)$ for every network $Q$.
\end{theorem}

Section~\ref{sec:bouquet} determines the value for equal loops joined at one point.
Section~\ref{sec:lose} characterizes the best partition and shows that a network without a
centroid has a connected split into halves or three large parts, each attached at a single
point. Section~\ref{sec:profile} bounds the value from the piece lengths at a centroid, and
Section~\ref{sec:three} gives a defense that concentrates probability at the three points
of attachment. Section~\ref{sec:ratio-proof} proves the theorem, and
Section~\ref{sec:near} describes the networks on which the ratio is close to $C$.

\subsection{Equal loops at a common point}\label{sec:bouquet}

\begin{proposition}\label{prop:bouquet}
Let $Q$ consist of $n\ge2$ loops of length $1/n$ joined at one point. Then $V(Q)=n/(n^{2}+4)$.
\end{proposition}
\begin{proof}
For the lower bound, take the $n$ loops without their common point and the two sets of
half-loops through it, with every midpoint assigned to the first of these two sets, as in
Example~\ref{ex:loops}. Each point belongs to exactly two sets, so weights of $1/2$ give a
fractional partition, and Proposition~\ref{prop:fractional} yields $V\ge n/(n^2+4)$.

For the upper bound, the defender places the trap uniformly on the network with
probability $p=4n/(n^2+4)$ and at the common point otherwise. A connected set of length $s$
through that point earns $ps(1-s)\le p/4$. Any other connected set has $s\le1/n$ and earns
at most $(1-p/n)/n=p/4$, since $s(1-ps)$ increases up to $s=1/n$.
\end{proof}

For even $n$, keeping $n/2$ loops separate and merging the others with the common point
gives a partition that attains this value. For odd $n\ge3$,
Proposition~\ref{prop:bestpart}(a) below gives the best partition guarantee of the
symmetric star, $(n^2-1)/(n(n^2+3))<n/(n^2+4)$ (Remark~\ref{rem:ll}), so no partition is
optimal.

\subsection{Connected splits and the best partition}\label{sec:lose}

A \emph{connected split} partitions $Q$ into two connected sets, called its \emph{sides}.
Let $b=b(Q)$ be the smallest possible length of the larger side. We call a split attaining
$b$ a \emph{most balanced} split. By Lemma~\ref{lem:partition}, the best guarantee from a
split is $b(1-b)$, and by Lemma~\ref{lem:quarter} a split into halves gives $V=\Vp=1/4$. In
Example~\ref{ex:tree} the sides of a most balanced split have $6$ and $12$ units, and
$b=2/3$.

A most balanced split exists. If both sides of a split contain nodes, each \emph{crossing
arc}, which joins nodes of different sides, is cut once, and every other arc lies on the
side of its endpoints. For a fixed division of the nodes, moving the cuts gives the first
side every length in a closed interval, since a whole open crossing arc may go to either
side. If one side contains no node, it is an interval inside an arc on a cycle, of any
length up to that of the arc. The possible lengths of a side thus form a finite union of
closed intervals.

\begin{observation}[Short attachments]\label{lem:short}
We call $H\subseteq Q$ an \emph{attachment} at $c\notin H$ if every path from $H$ to
$Q\setminus(H\cup\{c\})$ passes through $c$. If a defense guarantees $v$ and
$\lambda(H)\le v$, then moving all trap probability from $H$ to $c$ preserves the guarantee.
Indeed, only a connected set that meets $H$ and avoids $c$ can lose trap probability.
Such a set lies entirely in $H$, so it earns at most $\lambda(H)\le v$.
\end{observation}

Suppose now that the network has no centroid. We look for a split into halves by a
\emph{sweep} through connected sets that grow by one node at a time. If none of them
gives a half, the jump across $1/2$ reveals three large attachments. For
vertex-weighted graphs, Chleb\'ikov\'a~\cite[Lemma~7 and Theorem~6]{Chl96} gives the
reduction to one block and the one-third bound. Our sweep allows cuts inside arcs and
identifies the attachment points used in the defense.

The sweep rests on two standard notions for a connected simple graph $G$. A \emph{cut node}
is a node whose removal disconnects $G$, and a \emph{block} is a maximal connected subgraph
with no cut node of its own. Each arc belongs to one block, which is either a bridge with
its endpoints or a subgraph containing a cycle. The \emph{block--cut tree} has a vertex for
each block and each cut node, with an edge $xB$ when $x\in B$~\cite[Section~3.1]{Die17}.
Thus each component of $G-x$ at a cut node $x$ contains $B-x$ for exactly one block $B$
incident to $x$. If $G$ has no cut node and the nodes $s,t$ are adjacent, then $G$ has an
\emph{$st$-numbering}~\cite{LEC67,ET76}, that is, an ordering $v_1=s,v_2,\ldots,v_N=t$ of
its nodes in which every intermediate node has both an earlier and a later neighbor.

\begin{lemma}[Three attachments]\label{lem:sweep}
Let $Q$ be a network without a centroid. Then $Q$ has a connected split into two sides of length $1/2$, or
there are a number $d$ with $1/3<d<1/2$, three distinct points $x_{1},x_{2},x_{3}$ of $Q$ and pairwise
disjoint sets $H_{1},H_{2},H_{3}\subseteq Q$ with the following properties.
\begin{enumerate}[label=\textup{(\alph*)},leftmargin=*,beginpenalty=10000]
\item $Q$ has a connected split with sides of lengths $d$ and $1-d$.
\item Each $H_i$ is an attachment at $x_i$ in the sense of Observation~\ref{lem:short},
and $x_i\notin H_k$ for $k\ne i$.
\item $1-2d\le\lambda(H_{i})\le d$ for $i=1,2,3$, and $\lambda(H_{1})+\lambda(H_{2})+\lambda(H_{3})<1$.
\end{enumerate}
\end{lemma}
\begin{proof}
Subdivide loops and parallel arcs to obtain a simple graph without changing the network.

We first choose a block. At each cut node $x$, exactly one piece of $Q\setminus\{x\}$ has
length greater than $1/2$. In the block--cut tree, direct the edge $xB$ toward $B$ if
$B\setminus\{x\}$ lies in this piece, and toward $x$ otherwise. The finite tree has a sink,
and the sink is a block $B$, the \emph{sink block}, because every cut node has an outgoing
edge. For each node $x$ of $B$, let $H_x$ be the union of the pieces of $Q\setminus\{x\}$
that do not meet $B$. These sets partition $Q\setminus B$, each $H_x$ is an attachment at
$x$, and the lengths $h_x=\lambda(H_x)$ are less than $1/2$ by the choice of $B$. If $B$
were a bridge $xx'$, the point at distance $1/2-h_x$ from $x$ would be interior to the
bridge, since $h_{x'}<1/2$, and would be a centroid. Hence $B$ contains a cycle: it has at
least three nodes and no cut node of its own.

We now sweep through $B$. Let $s$ and $t$ be the nodes with the largest and the second
largest $h_x$, and take an $st$-numbering $v_1=s,\ldots,v_N=t$ of $B$, adding the arc $st$
temporarily if necessary. The added arc is incident to no intermediate node, so each
\emph{prefix} $\{v_1,\ldots,v_i\}$ with $1\le i<N$ and its complement induce connected
subgraphs of $B$. Assign each $H_x$ to the side of $x$. For the prefix ending at $v_i$, let
$\alpha_i$ be the total length of its attachments and internal arcs, and let $\gamma_i$ be
the total length of the crossing arcs. Cutting each crossing arc once realizes every prefix
length in $J_i=[\alpha_i,\alpha_i+\gamma_i]$, with both sides connected. At an extreme cut
the whole open arc goes to one side and its endpoints stay with their respective nodes.
Since every newly internal arc was a crossing arc,
\begin{equation}\label{eq:jumps}
\min J_1=h_s,\qquad \max J_{N-1}=1-h_t,\qquad
\min J_{i+1}-\max J_i\le h_{v_{i+1}}\quad(1\le i\le N-2).
\end{equation}

Let $d$ be the maximum of $\min(y,1-y)$ over the union of the intervals $J_i$. Then $Q$ has
a connected split with sides of lengths $d$ and $1-d$, and $d\ge h_s$ because $h_s\in J_1$.
If $d=1/2$, this is a split into halves. Let $d<1/2$. Then no interval meets the gap
$(d,1-d)$. Since $J_1$ contains $h_s\le d$ and $J_{N-1}$ contains $1-h_t>1/2$, some $J_i$
lies below the gap and $J_{i+1}$ above it. By \eqref{eq:jumps} and the choice of $s$ and
$t$,
\[
1-2d\le\min J_{i+1}-\max J_i\le h_{v_{i+1}}\le h_t\le h_s\le d .
\]
The distinct nodes $s$, $t$ and $v_{i+1}$ with their attachments therefore satisfy (b) and
the bounds on $\lambda(H_i)$ in (c). The three attachments omit $B$, which has positive
length, so their lengths sum to less than one. Hence $3(1-2d)<1$, that is, $d>1/3$.
\end{proof}

\begin{figure}[ht]
\centering
\begin{tikzpicture}[font=\small, line cap=round]
\coordinate (s) at (0,0);
\coordinate (t) at (2.6,0);
\coordinate (v) at (1.3,1.32);
\draw[thick] (s)--node[below]{$1$}(t)--node[right]{$1$}(v)--node[left]{$1$}(s);
\draw[line width=1.6pt,blue!55!black] (s)--(-.85,-.65) node[above left=-1pt]{$H_s$}
(t)--(3.45,-.65) node[above right=-1pt]{$H_t$}
(v)--(1.3,2.24) node[right]{$H_v$};
\fill (s) circle(2pt) node[left=2pt]{$s$};
\fill (v) circle(2pt) node[above right=2pt]{$v$};
\fill (t) circle(2pt) node[right=2pt]{$t$};
\begin{scope}[shift={(4.7,0)},x=.45cm]
\fill[black!6] (7,-.08) rectangle (11,1.76);
\draw[->] (-.25,0)--(18.65,0);
\foreach \p in {0,5,7,9,11,13,18}{
  \draw (\p,.07)--(\p,-.07) node[below]{$\p$};}
\draw[dashed] (9,.08)--(9,1.8) node[above]{$1/2$};
\draw[densely dotted] (7,.08)--(7,1.76) (11,.08)--(11,1.76);
\foreach \a/\b/\h/\i in {5/7/1.26/1,11/13/.64/2}{
 \draw[line width=1.6pt,blue!55!black] (\a,\h)--(\b,\h);
 \fill[blue!55!black] (\a,\h) circle(1.8pt) (\b,\h) circle(1.8pt);}
\node[left] at (5,1.26) {$J_1$};
\node[right] at (13,.64) {$J_2$};
\node at (9,-.85) {Prefix length in units of $1/18$};
\end{scope}
\end{tikzpicture}
\caption{A sweep in the order $s,v,t$. Each attachment has length $5$ in the indicated
units. The two crossing arcs let the first prefix range from $5$ to $7$ and the second
from $11$ to $13$. The shaded gap contains the half at $9$, so $d=7/18$.
The jump of $4$ is at most the length of $H_v$, and $H_s,H_t$ are at least as long.}
\label{fig:sweep}
\end{figure}
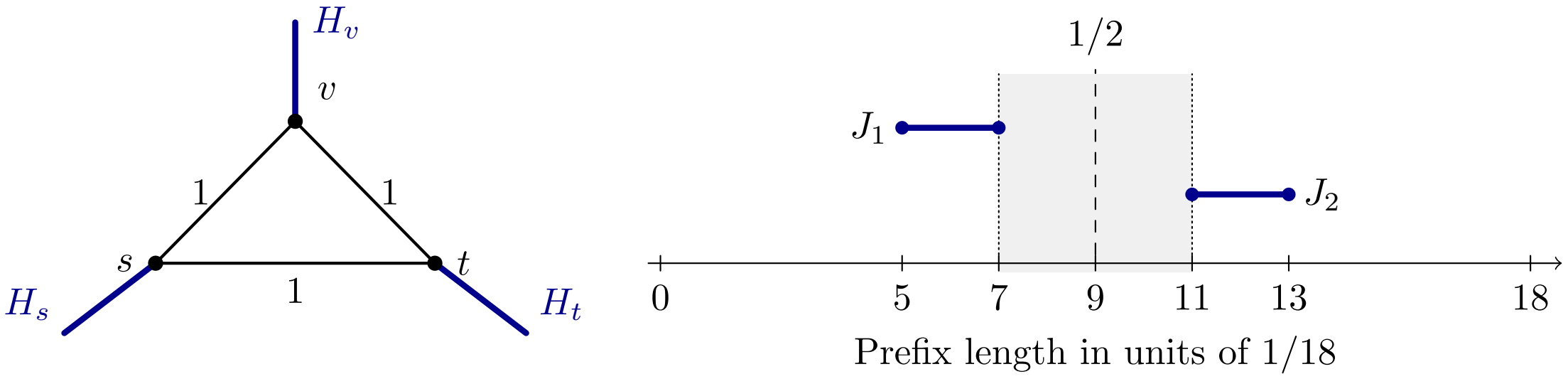

Figure~\ref{fig:sweep} illustrates the jump. The sweep maximizes the smaller side only over
the intervals $J_i$. Thus $d\le1-b$, and a different split may give halves even when
$d<1/2$ (Corollary~\ref{cor:algorithm}).

\begin{samepage}
\begin{proposition}[Splits]\label{prop:splits}
Let $Q$ be a network.
\begin{enumerate}[label=\textup{(\alph*)},leftmargin=*]
\item If $Q$ has a centroid and $a_{1}$ is the length of the longest piece that it leaves, then
$b(Q)=1-a_{1}$.
\item If $Q$ has no centroid, then $b(Q)<2/3$.
\item The number $2/3$ in \textup{(b)} cannot be lowered: the triangle with three arcs of length $1$ and a
pendant arc of length $n\ge1$ at each node, scaled to total length $1$, has no centroid and
$b=(2n+1)/(3n+3)$.
\end{enumerate}
\end{proposition}
\end{samepage}
\begin{proof}
(a) A side that misses the centroid lies in a single piece and has length at most $a_1$, so
the other side has length at least $1-a_1$. The longest piece and its complement, which is
connected through the centroid, attain this bound.

(b) By Lemma~\ref{lem:sweep}, $Q$ has a split into halves or a split whose larger side has
length $1-d<2/3$.

(c) We work before scaling. Removing any point leaves a component of length at least
$2n+3$, which contains two triangle nodes and their pendant arcs, so there is no centroid.
One side of any split contains at most one triangle node and has length at most $n+2$. A
triangle node with its pendant arc and the two incident triangle arcs, without the other
nodes, has this length and a connected complement. Since $n+2\le(3n+3)/2$, the larger side
has length $2n+1$.
\end{proof}

The next proposition shows that cutting the pieces at a centroid into smaller parts cannot
improve on the best centroid partition, and that without a centroid a most balanced split
is a best partition.

\begin{proposition}[The best partition]\label{prop:bestpart}
Let $Q$ be a network.
\begin{enumerate}[label=\textup{(\alph*)},leftmargin=*]
\item If $Q$ has a centroid that leaves pieces of lengths $a_{1}\ge\dots\ge a_{m}$, then
\[
\Vp(Q)=\max_{1\le j<m}\ \frac{j}{\sum_{i\le j}\frac1{a_{i}}+\frac{1}{1-a_{1}-\dots-a_{j}}} .
\]
This is the value of the star with arcs of lengths $a_{1},\dots,a_{m}$. The supremum is attained by the
partition into the $j$ longest pieces and the rest of $Q$, for a $j$ that attains the maximum.
\item If $b(Q)\le2/3$, then $\Vp(Q)=b(1-b)$, attained by a most balanced connected split. By
Proposition~\ref{prop:splits}, this covers every network without a centroid and every network with a
centroid and $a_{1}\ge1/3$.
\end{enumerate}
\end{proposition}
\begin{proof}
(a) Consider any partition, and let $S$ be the part that contains the centroid. Every
other part lies in one piece $C_i$. Transfer the partition to the star with arms of lengths
$a_1,\dots,a_m$: on arm $i$, a segment of length $\lambda(S\cap C_i)$ next to the center is
followed by consecutive segments with the lengths of the other parts of positive length in
$C_i$. The center belongs to the part that represents $S$, and each shared endpoint to one
of its two segments. The parts of positive length keep their lengths, so by
Lemma~\ref{lem:partition} the best guarantee on the partition is unchanged, and it is at
most the value of the star. Theorem~\ref{thm:tree} gives this value as the maximum in the
statement. Conversely, the $j$ longest pieces and the rest of $Q$, which is connected
through the centroid, form a partition that guarantees the $j$th term of the maximum.

(b) Consider a partition with at least two parts of positive length, and let
$s_1,\ldots,s_k$ be the lengths that a best attack on it uses, as in
Lemma~\ref{lem:partition}. If $k\ge3$, the Cauchy--Schwarz inequality gives
\[
B=\frac{k-1}{\sum_{i=1}^k 1/s_i}\le\frac{k-1}{k^2}\le\frac29\le b(1-b).
\]
If $k=2$, start with weight one on each of the two parts. The extension in the proof of
Proposition~\ref{prop:fractional} assigns each uncovered element to one of the two growing
connected sets. It creates no new part and keeps the two sets disjoint. The result is a
connected split with sides of lengths $\sigma\ge s_1$ and $1-\sigma\ge s_2$. Hence
\[
B=(1/s_1+1/s_2)^{-1}\le\sigma(1-\sigma)\le b(1-b).
\]
A most balanced split attains the last bound.
\end{proof}

\subsection{Bounding the value with a centroid}\label{sec:profile}

Let $a_1$ be the length of the longest piece at a centroid of $Q$. The defense of
Lidbetter and Lin~\cite[Section~4.5]{LL26} gives a first bound. With probability
$p=4a_1/(1+4a_1^2)$ the trap is placed uniformly on $Q$, and otherwise at the centroid.
Then
\begin{equation}\label{eq:cbound}
 V(Q)\le\frac{a_1}{1+4a_1^2}.
\end{equation}
Indeed, a connected set that misses the centroid has length $y\le a_1$ and earns
$y(1-py)\le a_1(1-pa_1)$, since $a_1\le1/(2p)$, and a set through the centroid earns
$py(1-y)\le p/4$. The two bounds agree.

This bound suffices when $a_1\ge1/3$. For smaller $a_1$ the ratio of \eqref{eq:cbound}
to $\Vp$ can reach $27/25$~\cite{LL26}: with $a_1=1/6$ and $n\ge20$ further pieces of
length $5/(6n)$, the bound is $3/20$ and $\Vp=5/36$. To improve it we vary the density from
piece to piece. An optimal partition can be formed from whole pieces. The next lemma allows
a fraction of one further piece in the formula for its guarantee, which gives a defense on
the given network and the best possible upper bound when only the piece lengths are known.

\begin{lemma}[Sharp bounds from the centroid]\label{lem:profile}
Fix the positive lengths $a_1\ge\cdots\ge a_q$ of the pieces at a centroid.
Write $A_j=\sum_{i\le j}a_i$, $R_j=\sum_{i\le j}1/a_i$, with $A_0=R_0=0$,
and let $W$ be the best partition guarantee in Proposition~\ref{prop:bestpart}(a). Define
\begin{equation}\label{eq:profile}
 U_*=\max\left\{W,\,
 \max_{\substack{0\le j<q,\ 0\le r\le1\\A_j+r a_{j+1}\le1/2}}
 \frac{j+r}{R_j+r/a_{j+1}+1/(1-A_j-r a_{j+1})}\right\}.
\end{equation}
Over all networks with these piece lengths, the minimum of $V$ is $W$ and the supremum is $U_*$.
On each such network and for any $v\ge U_*$, the defense that puts probability
$p_i=(1-v/a_i)^+$ uniformly on piece $i$ and the rest at the centroid guarantees $v$.
\end{lemma}
\begin{proof}
The minimum is $W$, because $V\ge\Vp=W$ on every such network by
Proposition~\ref{prop:bestpart}(a), with equality on the star by Theorem~\ref{thm:tree}.

Let $v\ge U_*$. By Lemma~\ref{lem:W}(a) and $v\ge W$, $p_i\le a_i\le1/2$ and $a_i\le2v$, so the defense
is well defined. Its densities $D_i=p_i/a_i$ are nonincreasing in $i$, since $(1-v/a)/a$
increases up to $a=2v$. A connected set that misses the centroid lies in one piece $i$ and
earns at most $a_i(1-p_i)\le v$, since $x(1-D_ix)$ is nondecreasing up to $x=a_i$.

For a connected set that contains the centroid, let $z$ be the length that it omits. The
probability that it omits is at most $M(z)$, the largest probability of any set of length
$z$, which is obtained by omitting length in the order of decreasing density. It suffices
to bound $(1-z)M(z)$ for $z\le1/2$, since $M(z)/z$ and $z(1-z)$ are nonincreasing beyond
that point, and for omissions of positive density, since omitting length of zero density
only lowers the payoff. Such an omission consists of the first $j$ pieces and a fraction
$r$ of the next, so that
\[
 z=A_j+ra_{j+1},\qquad M(z)=j+r-v(R_j+r/a_{j+1}).
\]
Thus $(1-z)M(z)\le v$ by \eqref{eq:profile}.

Section~\ref{ec:profile} of the electronic companion proves that the supremum is $U_*$, on
stars in which one arm is replaced by parallel arcs.
\end{proof}

\subsection{A defense using three attachments}\label{sec:three}

Suppose that the sweep finds no split into halves. Moving some probability of the uniform
defense from each attachment to its point of contact can help the attacker only on sets
confined to that attachment. We move just enough that the bound for a set of reward $d$
reaches our target. A larger set that meets two attachments must then contain both points
of contact and their point masses. Balancing these two constraints for attachments of
equal reward determines the constant $C$.

We state the estimate for a normalized reward measure $\rho$ on a network or for vertex
weights on a finite graph. Its quadratic term also gives the stability estimate of
Section~\ref{ec:stability}.

\begin{lemma}[Defense with three attachments]\label{lem:three-defense}
Let $1/3\le d\le1/2$. Suppose three disjoint measurable sets $A_i$ contain respective points $x_i$
and have rewards $1-2d\le h_i=\rho(A_i)\le d$. Suppose every connected set meeting
both $A_i$ and its complement contains $x_i$. Then, with $C=(10-\sqrt2)/8$,
\[
V\le\left(C-\tfrac14(d-\tfrac13)^2\right)d(1-d).
\]
\end{lemma}
\begin{proof}
Let $t=d-1/3$, $\kappa=C-1$, $k=\kappa-t^2/4$ and $U=(1+k)d(1-d)$. If $d\ge3/8$, drawing
the trap from $\rho$ gives $V\le1/4\le U$, since $1/(4d(1-d))+t^2/4$ is convex in $d$ and
below $C$ at $3/8$ and $1/2$.

Let $d<3/8$. Moving a fraction $\eta$ of the probability in each $A_i$ to $x_i$ leaves at
least $(1-\eta)x$ on any set of reward $x$. The resulting payoff bound equals $U$ at $x=d$
if $d(1-d)+\eta d^2=U$. This gives $\eta=k(1-d)/d$ and the defense
\[
\mu=\rho+\eta\sum_{i=1}^{3}\bigl(h_i\delta_{x_i}-\rho|_{A_i}\bigr),
\qquad 0<\eta\le2\kappa<1 .
\]
A set of reward $x\le d$ therefore earns at most
\[
x(1-(1-\eta)x)\le d(1-(1-\eta)d)=U .
\]
Now let $S$ be a connected set of reward $x=\rho(S)>d$. It is contained in no $A_i$, since
$h_i\le d$, so it contains $x_i$ whenever it meets $A_i$. Hence $\mu(S)\ge x$. We
distinguish two cases.

First, suppose that $S$ contains at most one of the three points. Then it misses two of
the sets $A_i$ entirely, so $x\le L=4d-1\le1/2$ and its payoff is at most $L(1-L)$. Since
\[
(8-4\sqrt3)d(1-d)-L(1-L)
=(8+4\sqrt3)\left(d-\frac{\sqrt3-1}{2}\right)^2
\]
and $8-4\sqrt3<C-1/2304\le1+k$, the payoff is at most $U$.

Second, suppose that $S$ contains at least two of the three points, and let $\tau=1-2d$.
The two points carry at least $2\eta\tau$ of the moved probability, in addition to the
probability $(1-\eta)x$ that remains on $S$. The payoff is at most
\[
x\bigl(1-2\eta\tau-(1-\eta)x\bigr)
\le\frac{(1-2\eta\tau)^2}{4(1-\eta)}.
\]
This bound is at most $U$ if and only if $G=4(1-\eta)U-(1-2\eta\tau)^2\ge0$. At $d=1/3$
the condition reduces to $4k-8k^2\ge1/4$, and the smaller root of $4k-8k^2=1/4$ is
$\kappa=(2-\sqrt2)/8$, which explains the constant $C=1+\kappa$.

For general $d$ we measure the imbalance between $d$ and $\tau$ by the
normalized product $w=d\tau/(d+\tau)^2$. Since $2/3\le\tau/d\le1$,
\[
 \frac6{25}\le w\le\frac14,\qquad
 \frac14-w=\frac{(d-\tau)^2}{4(d+\tau)^2}
 =\frac{9t^2}{4(1-d)^2}.
\]
Substituting $\eta=k(1-d)/d$ and $U=(1+k)d(1-d)$ gives
\[
 \frac{wG}{\tau^2}
 =\left(4k-8k^2-\frac14\right)
  +\left(\frac14-w\right)\left(1-\frac{16k^2}{w}\right).
\]
The first term is at least $-4(\kappa-k)=-t^2$.
Since $k\le\kappa<3/40$ and $w\ge6/25$, the last factor is at least $1/2$.
Thus $wG/\tau^2\ge-t^2+9t^2/[8(1-d)^2]\ge0$, as required.
\end{proof}

\subsection{Comparing the value with the best partition}\label{sec:ratio-proof}

\begin{proof}[Proof of Theorem~\ref{thm:ratio}]
(a) Let $a_1\ge\dots\ge a_q$ be the lengths of the pieces at a centroid of $Q$. By
Proposition~\ref{prop:bestpart}(a), $W=\Vp(Q)$ is the value of the star with arms of these
lengths, so Lemma~\ref{lem:W} applies. If $a_1\ge1/3$, \eqref{eq:cbound} and
$W\ge a_1(1-a_1)$ give
\[
\frac{V(Q)}{W}\le\frac1{(1-a_1)(1+4a_1^2)}\le\frac{27}{26},
\]
because the denominator equals $26/27$ at $a_1=1/3$ and has derivative
$(6a_1-1)(1-2a_1)\ge0$ on $[1/3,1/2]$.

Suppose $a_1<1/3$. By Lemma~\ref{lem:profile} it suffices to bound the
fractional terms in \eqref{eq:profile} by $27W/26$. For $j=0$ the term is
nondecreasing in $r$, since $ra_1\le1/2$, and at $r=1$ it equals $a_1(1-a_1)\le W$.

For $j\ge1$, let $a=a_{j+1}$, $c=1-A_j$, $y=c-ra\ge1/2$, $D=R_j+r/a+1/y$ and $x=a/c$, so
that the term is $(j+r)/D$. We have $x\le1/2$ and $cR_j\ge2$. Indeed, for $j=1$ this
follows from $c\ge2/3$ and $a\le a_1\le1/3$, and for $j\ge2$ from $c\ge1/2$,
$ja\le A_j\le1/2$ and $R_j\ge3j$.

Since $c-a>0$, the centroid partitions with the $j$ longest and with the $j+1$ longest
pieces as separate parts give $j\le W(R_j+1/c)$ and $j+1\le W(R_j+1/a+1/(c-a))$. We add
$1-r$ times the first inequality to $r$ times the second. Only the reciprocal of the
remaining length contributes an error, and we obtain
\[
 j+r\le W\left(D+\frac{r(1-r)a^2}{c(c-a)y}\right).
\]
Since $a^2/[c(c-a)]=x^2/(1-x)\le1/2$ and
\[
 yD=1+(1-rx)(cR_j+r/x)
 \ge1+(1-r/2)(2+2r)=3+r(1-r),
\]
we obtain
\[
 \frac{j+r}{D}\le W\left(1+\frac{r(1-r)}{2(3+r(1-r))}\right)
 \le\frac{27}{26}W ,
\]
where the last inequality uses $r(1-r)\le1/4$. This proves the inequality in (a). Equality
holds for three loops of length $1/3$ joined at one point, since
Propositions~\ref{prop:bouquet} and~\ref{prop:bestpart} give $V/\Vp=(3/13)/(2/9)=27/26$.

(b) By (a) and $27/26<C$, we may assume that $Q$ has no centroid. A split into halves
gives $V=\Vp=1/4$. Otherwise Lemma~\ref{lem:sweep} applies, and the sets
$A_i=H_i\cup\{x_i\}$ satisfy Lemma~\ref{lem:three-defense} with $\rho=\lambda$, so
$V\le Cd(1-d)\le C\,\Vp$.

(c) We work before scaling, with total length $T=3+3\varepsilon$ and values $TV$ and
$T\Vp$, and let $0<\varepsilon\le1$. Removing any point leaves a component of length at
least $2+3\varepsilon$, so there is no centroid. One side of any split contains at most one
triangle node and has length at most $1+2\varepsilon$. This length is attained by a node
with its loop and both incident triangle arcs without their far endpoints, and it is at
most half of the total length because $\varepsilon\le1$. Thus $b=(2+\varepsilon)/T$, and
Proposition~\ref{prop:bestpart}(b) gives $T\Vp=(1+2\varepsilon)(2+\varepsilon)/T$.

We need only a lower bound approaching the upper bound in (b). Let $z=m/n\in(0,1)$ with
positive integers $m$ and $n$. The attack uses two kinds of sets. The first kind consists
of the three loops without their nodes, each with weight $z/2$. For the second kind, number
the nodes cyclically. For each $i$, take the nodes $i$ and $i+1$ with their loops, the arc
joining them, and the arc from $i+1$ to $i+2$ without its far endpoint. Divide each of the
two loops into $n$ equal cells, assigning each boundary between cells to the cell on its
right, and arrange the $2n$ cells in a circular list. Omitting $m$ consecutive cells, while
retaining both nodes, gives one set for each of the $2n$ starting positions, and each of
these sets has weight $1/(4n)$. Figure~\ref{fig:gap} shows one of them.

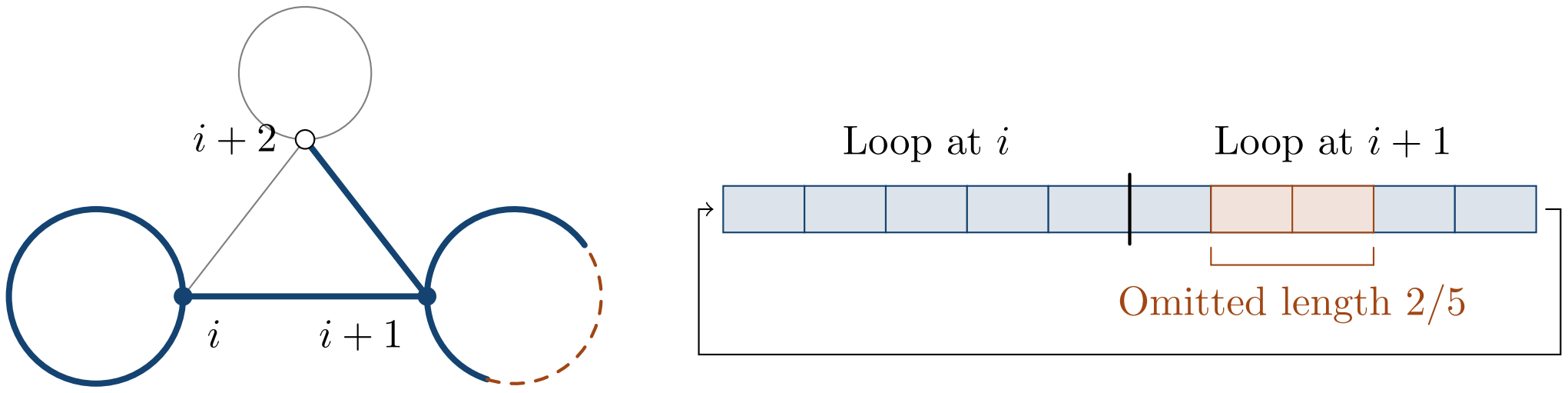
\begin{figure}[ht]
\centering
\begin{tikzpicture}[font=\small,line cap=round]
\definecolor{kept}{RGB}{20,67,113}
\definecolor{gap}{RGB}{160,70,20}
\coordinate (a) at (0,0);
\coordinate (b) at (2.1,0);
\coordinate (c) at (1.05,1.35);
\draw[gray] (c)--(a) (1.05,1.92) circle (.57);
\draw[kept,line width=1.5pt] (a)--(b)--(c)
(-.75,0) circle (.75);
\draw[kept,line width=1.5pt] (b) arc[start angle=180,end angle=252,radius=.75]
(2.85,0) ++(396:.75) arc[start angle=396,end angle=540,radius=.75];
\draw[gap,dashed,thick] (2.85,0) ++(252:.75) arc[start angle=252,end angle=396,radius=.75];
\fill[kept] (a) circle(2.3pt) node[below right=2pt,black]{$i$}
(b) circle(2.3pt) node[below left=2pt,black]{$i+1$};
\draw[fill=white] (c) circle(2.3pt) node[left=3pt]{$i+2$};
\begin{scope}[shift={(4.65,.55)},x=.70cm]
\node at (2.5,.76) {Loop at $i$};
\node at (7.5,.76) {Loop at $i+1$};
\foreach \x in {0,...,9}{
 \draw[fill=kept!15,draw=kept] (\x,0) rectangle ++(1,.4);}
\draw[fill=gap!15,draw=gap] (6,0) rectangle (8,.4);
\draw[gap] (7,0)--(7,.4);
\draw[thick] (5,-.1)--(5,.5);
\draw[gap] (6,-.13)--(6,-.28)--(8,-.28)--(8,-.13);
\node[gap,below] at (7,-.31) {Omitted length $2/5$};
\draw[->,thin] (10.12,.2)--(10.3,.2)--(10.3,-1.05)--(-.3,-1.05)--(-.3,.2)--(-.12,.2);
\end{scope}
\end{tikzpicture}
\caption{One attack in the sharpness construction with $n=5$ and $m=2$.
The solid dark arcs are retained. The dashed gap consists of two consecutive cells
in the circular list on the right. The gap may cross from one loop to the other.
Both selected nodes always remain in the attack.}
\label{fig:gap}
\end{figure}

Each of these sets is connected, because every retained segment of a loop reaches its node
and the two nodes are joined. The weights form a fractional partition. Indeed, each node
and each point inside a triangle arc belongs to all $2n$ sets for two values of $i$, with
total weight $1$. A loop point other than its node is omitted from exactly $m$ sets for
each of two values of $i$, so its load is $z/2+2(2n-m)/(4n)=1$. The sets of the second kind
have length $2+2\varepsilon-z$, so Proposition~\ref{prop:fractional} gives
\[
 TV\ \ge\ \frac{1/3+z}{z+1/(2+2\varepsilon-z)} .
\]

As $\varepsilon\downarrow0$, the right side tends to $\phi(z)=(1/3+z)/(z+1/(2-z))$ and
$T\Vp$ tends to $2/3$. The derivative of $\phi$ has the sign of $1-2z-z^2$, so $\phi$ is
largest at $z=\sqrt2-1$. Letting rational $z$ tend to this number, we get
\[
 \liminf_{\varepsilon\downarrow0}\frac{V}{\Vp}
 \ \ge\ \frac32\,\frac{1/3+\sqrt2-1}{\sqrt2-1+1/(3-\sqrt2)}
 =\frac{10-\sqrt2}{8}.
\]
Part (b) supplies the reverse bound.
\end{proof}

\subsection{Near equality}\label{sec:near}

The proof of Theorem~\ref{thm:ratio}(b) gives a stronger bound when the sweep parameter
$d$ is far from $1/3$. Consequently, if $V/\Vp$ is close to $C$, the network must have
three attachments of nearly equal length, as in the family $Q_\varepsilon$.

\begin{corollary}[Stability]\label{cor:stability}
Let $C$ be the constant of Theorem~\ref{thm:ratio}.
\begin{enumerate}[label=\textup{(\alph*)},leftmargin=*,beginpenalty=10000]
\item $V(Q)<C\,\Vp(Q)$ for every network $Q$: the constant $C$ is not attained.
More precisely, $V(Q)\le\bigl(C-\tfrac1{384}(d-\tfrac13)\bigr)\,\Vp(Q)$ for every network $Q$ without a
centroid and without a connected split into two sides of length $1/2$, where $d$ is as in
Lemma~\ref{lem:sweep}.
\item Let $0\le\delta\le1/36864$, and let $Q$ be a network with $V(Q)\ge(C-\delta)\,\Vp(Q)$. Then $Q$ has no
centroid and no connected split into two sides of length $1/2$, and for $d$ and $H_{1},H_{2},H_{3}$ as in
Lemma~\ref{lem:sweep} and $i=1,2,3$
\[
d\ \le\ \tfrac13+2\delta,\qquad \tfrac13-4\delta\ \le\ \lambda(H_{i})\ \le\ \tfrac13+2\delta,
\qquad \lambda\bigl(Q\setminus(H_{1}\cup H_{2}\cup H_{3})\bigr)\ \le\ 12\delta .
\]
\end{enumerate}
\end{corollary}

Parts (a) and (b) are parts (a) and (c) of Corollary~\ref{cor:stability-full} in the electronic companion,
which gives two further bounds and is proved there.

The linear order in part (a) is sharp. On $Q_\varepsilon$ the sweep can isolate a triangle
node with both incident arcs, which gives $d-1/3=\varepsilon/(3+3\varepsilon)$. By
continuity in $z$, the lower bound in the proof of Theorem~\ref{thm:ratio}(c) holds with
$z=\sqrt2-1$. Dividing it by $T\Vp$ and expanding at $\varepsilon=0$ gives
$C-V/\Vp\le \tfrac12(9-3\sqrt2)(d-1/3)+O(\varepsilon^2)$.

\section{Computation and exact optimality}\label{sec:computation}

\subsection{A linear-time algorithm for both players}\label{sec:algorithm}

Proposition~\ref{prop:bestpart} characterizes the best partition. With a centroid, a best
partition can be found in linear time. Without a centroid, finding a most balanced split is NP-hard
(Proposition~\ref{prop:hard}). However, the split returned by the sweep of
Lemma~\ref{lem:sweep} already satisfies the bound of Theorem~\ref{thm:ratio}(b). The
algorithm also returns a defense, so the two guarantees bound the value from both sides.

The input lists the nodes and the $m$ arcs, each arc with its endpoints and length. A connected
network with $m$ arcs has at most $m+1$ nodes. An \emph{operation} is an addition, subtraction,
multiplication, division or comparison of two real numbers, or one step of a random access
machine on these lists. We make no claim about bit complexity. We allow the fixed constant
$\sqrt2$ in the formulas, and a number involving one further square root is returned as an
exact expression that specifies its radicand and the nonnegative root.

\begin{corollary}[Both strategies and a certified gap]\label{cor:algorithm}
\begingroup\interlinepenalty=10000
Let $Q$ have $m$ arcs and total length one. A procedure with $O(m)$ operations returns a
partition strategy $\sigma$, a defense $\mu$ and numbers $g$ and $U$ such that, for every
point $x$ and every connected set $S$,
\begin{equation}\label{eq:certificate}
 u(\sigma,x)=g\le\Vp(Q)\le V(Q)\le U\le
 \min\{1/4,Cg\},\qquad u(S,\mu)\le U,\qquad C=(10-\sqrt2)/8 .
\end{equation}
\endgroup
Thus each strategy is within $U-g$ of
the value, and
\[
 U-g\le(1-1/C)U\le(1-1/C)/4<0.01706 .
\]
The factor $C$ cannot be lowered when the attack is a partition.
\begin{enumerate}[label=\textup{(\alph*)},leftmargin=*]
\item With a centroid, the procedure returns $g=\Vp(Q)$ and $U\le27g/26$,
so $U-g\le1/108$.
On a tree $U=g$, and both strategies are optimal.
\item Without a centroid, it returns a split with sides of lengths $d$ and $1-d$, where
$1/3<d\le1/2$, and $g=d(1-d)$. If $d=1/2$, then $g=U=1/4$.
\item In \textup{(b)} the split returned need not be a most balanced one. If $Q$ has a connected split into
two sides of length $1/2$ and the procedure returns $d<1/2$, then $d\ge3/8$; and there is such a network on
which it returns $d=7/15$, whatever choices it makes.
\end{enumerate}
\end{corollary}

\begin{proof}
We first look for a centroid. Subdividing each loop twice and, in each class of parallel
arcs, all but one arc once takes linear time (Section~\ref{ec:implementation}) and gives a
simple graph with at most $3m$ arcs. We compute its block--cut tree by depth-first search
\cite{Tar72} and give each block the sum of its arc lengths and each cut node weight zero.
For a cut node $x$ of a block $B$, let $\ell(x,B)$ be the total weight on the $B$ side of the
tree edge $xB$. These are the lengths of the pieces at $x$. Rooting the tree and summing
subtree weights gives all of them in $O(m)$ operations, since the opposite side has the
complementary weight.

A cut node is a centroid if and only if all its piece lengths are at most $1/2$.
The only other candidates are interior points of bridges, since removing any
other point leaves the network connected. For a bridge $B$ with endpoints $x$ and $y$, let
$h_x=1-\ell(x,B)$ if $x$ is a cut node and $h_x=0$ otherwise, and define $h_y$ likewise.
The bridge has an interior centroid if and only if $h_x,h_y<1/2$, at distance $1/2-h_x$
from $x$. Testing all candidates takes linear time.

(a) A centroid inside a bridge gives a split into halves, which is returned with the uniform
defense and $g=U=1/4$. Otherwise the centroid is a cut node with piece lengths
$a_1\ge\cdots\ge a_q$. Median selection \cite{BFPRT73} and a monotone test on prefix sums
find the maximizing prefix of Proposition~\ref{prop:bestpart}(a) in $O(q)$ operations,
without sorting (Section~\ref{ec:profile}). The procedure returns the corresponding
partition with inverse-length probabilities and $g=W$. On a tree it returns the
defense of Definition~\ref{def:mu} and $U=W$: a traversal gives all descendant lengths, and
each arc has at most one change of density, located by the threshold $l_j$ in (M2).
On any other network it returns the defense of Lemma~\ref{lem:profile} and $U=U_*$.
Since $U_*$ is a supremum of values, Theorem~\ref{thm:ratio}(a) and Lemma~\ref{lem:quarter} give
$U_*\le27W/26$ and $U_*\le1/4$. The same selection evaluates $U_*$ in $O(q)$ operations with at
most one square root, and the defense with $v=\min\{27W/26,1/4\}$ gives the stated ratio with none
(Section~\ref{ec:profile}).

(b) Without a centroid, the same incidence weights identify the sink block $B$ of
Lemma~\ref{lem:sweep}. A scan selects the two nodes of $B$ with the largest $h_x$, and the
$st$-numbering of the lemma is computed in linear time~\cite{ET76}. A scan of the arcs gives
the total lengths of the arcs from each node to earlier and to later nodes, and the
recurrences in Section~\ref{ec:implementation} then give all intervals $J_i$ in one pass
through the numbering. The procedure chooses a point $y$ closest to $1/2$ in these intervals
and, for a prefix $i$ with $y\in J_i$, assigns a total length $y-\alpha_i$ of the crossing
arcs to the prefix, filling them in any order. A search from the nodes of $B$ that skips the
arcs of $B$ assigns the attachments. The total cost is $O(m)$.

Let $d=\min(y,1-y)$. The shorter side is chosen with probability $1-d$ and the other side
with probability $d$, which gives $g=d(1-d)$. If $d\ge3/8$, the procedure returns the uniform
defense and $U=1/4$.
Otherwise, for the three attachments from the sweep, let $A_i=H_i\cup\{x_i\}$,
$t=d-1/3$ and $\eta=(C-1-t^2/4)(1-d)/d$. The procedure returns
\[
 \mu=\lambda+\eta\sum_{i=1}^3
 \left(\lambda(A_i)\delta_{x_i}-\lambda|_{A_i}\right),\qquad
 U=(C-t^2/4)g ,
\]
or the uniform defense and $U=1/4$ if this $U$ exceeds $1/4$.
Lemma~\ref{lem:three-defense} proves the guarantee, including when a different split
gives halves. Recording these densities and atoms takes one additional scan.

In every case the returned partition has parts of positive lengths $s_1,\ldots,s_k$, and
part $i$ is chosen with probability $(1/s_i)/\sum_j(1/s_j)$. Every part then has the same
probability times length, and exactly one part contains $x$, so $u(\sigma,x)=g$ for
every $x$. This proves \eqref{eq:certificate}.
The factor $C$ cannot be lowered by Theorem~\ref{thm:ratio}(c), since $U/g\ge V/\Vp$.
Section~\ref{ec:missed} proves part (c).
\end{proof}

On the network of part (c), $g=56/225$ and $U=1/4$. The certified gap $1/900$ is the true distance
of the returned partition from the value, since a split into halves attains $1/4$.
We make no sharpness claim for the additive estimate $0.01706$.

\subsection{The complexity of exact recognition}

Deligkas et al.~\cite{DEGHO22} study the envy-free division of a
graph with divisible edges into connected pieces. For two agents with identical valuations
this requires two pieces of equal worth. They prove NP-hardness even when the pieces cannot
share a vertex~\cite[Theorem~5]{DEGHO22}. Their reduction uses the ladder below with zero
reward on its own arcs. For indivisible edges of equal length, Dyer and Frieze~\cite[Theorem~3.2]{DF85}
show that dividing the edges of a bipartite graph into two connected sets of equal size
is NP-complete. Their construction is nonplanar, and they leave the planar case open.

In our setting the arcs can be cut, every arc has positive length and the reward is length.
Hardness for the unrestricted game also requires a defense that rules out every attack
when the integer instance has no equal division.

\begin{proposition}[The value $1/4$ is hard to recognize]\label{prop:hard}
Suppose the arc lengths before normalization are positive integers encoded in binary.
Even on planar networks of maximum degree three, it is NP-hard to decide whether
$V(Q)=1/4$. The same holds for deciding whether $\Vp(Q)=1/4$ and for deciding
whether $Q$ admits a connected split into halves.
\end{proposition}

\begin{proof}
We reduce from \textsc{Partition} \cite{Kar72}. Given positive integers $c_1,\ldots,c_k$, we
append six copies of $c_0=1+\sum_i c_i$ to obtain $a_1,\ldots,a_n$ with sum
$A=7c_0-1$, so that each $a_i<A/6$. An equal division of the new list must put three copies
on each side, since one copy outweighs the original list. Thus the padding preserves the
answer.

The network is a ladder with pendant arcs. The ladder has two parallel paths
$u_1,\ldots,u_n$ and $v_1,\ldots,v_n$ and rungs $u_ix_iv_i$. Its total length is
$1/2$, divided equally among its $E=4n-2$ arcs. A pendant $P_i$ of length $a_i$ is attached at
each $x_i$, so the total length is $T'=A+1/2$. The graph is planar (draw each pendant in an incident face)
and has maximum degree three. Multiplying all lengths by $2E$ gives
positive integer lengths of polynomial encoding size and total length
$T=E(2A+1)$, with the same normalized game.

An equal division gives a connected split into halves. One side receives the upper path and
the upper open half of each rung, the other side receives the lower counterparts, and each
$x_i$ goes with $P_i$ to the side given by the division. Both sides are connected and have
length $T'/2$. Hence $\Vp=V=1/4$.

Conversely, suppose that no equal division exists. Let $\mu$ be the defense obtained from
normalized length by moving the probability of each pendant to its node $x_i$. A connected
set that avoids the ladder lies in one pendant and earns less than $1/6$. For any other
connected set $S$, let $\ell$ be its ladder length in the original units,
$J=\{i:x_i\in S\}$ and $z=\mu(S)$. Since $S$ can enter a pendant only through its
node, $T'z=\ell+\sum_{i\in J}a_i$ is at least the length of $S$. The ladder is too short to
compensate for an integer imbalance between the pendants: since $\sum_{i\in J}a_i$ is an
integer other than $A/2$ and $0\le\ell\le1/2$,
\[
 T'|z-1/2|
 \ge\left|\sum_{i\in J}a_i-A/2\right|-|\ell-1/4|
 \ge 1/2-1/4=1/4 .
\]
Thus the normalized payoff of $S$ is at most
\[
 z(1-z)\le \frac14-\frac{1}{4(2A+1)^2}.
\]
This bound exceeds $1/6$, so it holds for every connected set, and $V<1/4$.
Since a split into halves implies $\Vp=1/4$, which implies $V=1/4$,
the reduction proves all three claims.
\end{proof}

It follows that computing $\Vp(Q)$, finding a most balanced connected split and finding
a best partition are NP-hard. The reduction leaves room for approximation. The bound in
a no-instance can be arbitrarily close to $1/4$ (Section~\ref{ec:missed}).

\subsection{When finite mixtures fall short}\label{sec:triangle}

Does the attacker always have an optimal strategy with finite support? The triangle with
loops in Table~\ref{tab:loss}, with $\varepsilon=1/40$, shows that it does not.

\begin{samepage}
\begin{proposition}[The network $Q_{1/40}$]\label{prop:irrational}
Let $Q_{1/40}$ be the network of Theorem~\ref{thm:ratio}(c) with $\varepsilon=1/40$, that is, a triangle
with three arcs of length $1/40$ and a loop of length $1$ at each node, scaled to total length $1$. Then
\[
 \Vp(Q_{1/40})=\frac{378}{1681},\qquad
 V(Q_{1/40})=\frac{330520-3200\sqrt{185}}{1210689}=0.2370512116\ldots .
\]
The value is irrational. An optimal attack exists, and every optimal attack has infinite support.
\end{proposition}
\end{samepage}

Irrationality alone would allow a finite attack with cuts at irrational positions.
The proof in Section~\ref{ec:triangle} uses the equality cases of the defense to restrict
the sets that an optimal attack can use. Finitely many such sets would subdivide
the network into cells, and whatever the cell lengths, the incidence matrix of cells and
sets has only zero and one as entries. The resulting rational system of equal-payoff
conditions forces a particular set length to be rational, which contradicts the equality
cases.

Nevertheless, the finite attack in the proof of Theorem~\ref{thm:ratio}(c) with $z=2/5$
guarantees $2420/10209$, within $5.5\cdot10^{-6}$ of the value. Committing to a single
partition costs about $5.1\%$.

\section{Extensions}\label{sec:extensions}

The bounds of Theorem~\ref{thm:ratio} extend to rewards other than lengths. With a second
trap, partition strategies can fail to attain the value even on a tree.

\subsection{Rewards other than lengths}\label{sec:weighted}

Consider a network $Q$ with a reward measure $\nu$, or a \emph{weighted graph} $(\Gamma,w)$,
that is, the graph game of Section~\ref{sec:fractional} on a finite connected simple graph
$\Gamma$ with nonnegative vertex weights $w$. We normalize the total reward to one and
write $w(S)$ for the total weight of a vertex set $S$. In either model $V$ and $\Vp$ are as
in Section~\ref{sec:model}, and a centroid is a point (a vertex of a graph) whose deletion
leaves every component with reward at most $1/2$.

\begin{theorem}[Rewards other than lengths]\label{thm:weighted}
Let $C=(10-\sqrt2)/8$, as in Theorem~\ref{thm:ratio}.
\begin{enumerate}[label=\textup{(\alph*)},leftmargin=*]
\item For every weighted graph, $V(\Gamma,w)\le C\,\Vp(\Gamma,w)$, and
$V(\Gamma,w)\le\tfrac{27}{26}\Vp(\Gamma,w)$ if it has a centroid.
\item For every network $Q$ with a reward measure $\nu$, $V(Q,\nu)\le C\,\Vp(Q,\nu)$, and
$V(Q,\nu)\le\tfrac{27}{26}\Vp(Q,\nu)$ if $Q$ has a $\nu$-centroid.
\end{enumerate}
In both cases we construct a partition strategy and a defense that satisfy
\eqref{eq:certificate} with rewards in place of lengths. With a centroid, the partition
strategy attains the best partition value and $U\le27g/26$.
\end{theorem}

Length rewards already show sharpness in (b). The inequalities also cover $\Vp=0$, when $V=0$.
Section~\ref{ec:weighted} proves (a) by a version of the sweep for graphs
(Lemma~\ref{lem:bundles}) and transfers the bounds to networks by subdividing the arcs
once, at quantiles of the reward.

The procedure of Corollary~\ref{cor:algorithm} carries over to weighted graphs, with the components of
$\Gamma-x$ in place of the pieces of $Q\setminus\{x\}$ and the divisions $A_{i}$ of the proof of
Lemma~\ref{lem:bundles} in place of the splits of Lemma~\ref{lem:sweep}. With $N$ vertices and $M$ edges it returns
both strategies in $O(M+N)$ operations. For a reward measure on a network with $m$ arcs, it uses
$O(m)$ operations and queries for the reward of a point or of an interval of an arc, and at most
four queries for a quantile on an interval (Section~\ref{ec:weighted}).
Chleb\'ikov\'a~\cite{Chl96} gives a polynomial procedure for the split alone on weighted graphs.

\subsection{What changes with a second trap?}\label{sec:two-trap-example}

The defender now chooses two distinct points, and the attacker earns the reward only if the
set contains neither. Let $V_2$ be the supremum of the attacker's guarantees and
$V_{\mathrm{part},2}$ the corresponding supremum over partition strategies. With one trap,
each point removes the same contribution in a fractional partition. With two traps, a set
that contains both is lost only once.

\begin{proposition}[Two traps on a star]\label{prop:six-arms}
On a star with six equal arms of total length one and length rewards,
\[
 V_{\mathrm{part},2}=\frac19,\qquad
 V_2\ge\frac{10}{87}=\frac{30}{29}V_{\mathrm{part},2}>V_{\mathrm{part},2}.
\]
\end{proposition}

\begin{proof}
We take one arm as the unit of length. Parts of length zero can be discarded, and with at
most two parts the guarantee is zero. For an attack that chooses among $N\ge3$ disjoint sets
of lengths $s_i>0$ with probabilities $p_i$, order the contributions $u_i=p_is_i$
decreasingly and let $u_{N+1}=0$. The
defender removes the two largest, which leaves $\sum_{i>2}u_i$. With $h_j=u_j-u_{j+1}$ we
have
\[
 \sum_{i>2}u_i=\sum_{j\ge3}(j-2)h_j,\qquad
 1=\sum_i u_i/s_i=\sum_j h_j\sum_{i\le j}1/s_i .
\]
Thus it suffices to show that $(j-2)/\sum_{i\le j}(1/s_i)\le2/3$ for every $j\ge3$.

For $j\ge6$, the Cauchy--Schwarz inequality bounds this ratio by $6(j-2)/j^2\le2/3$.
For $3\le j\le5$, at most one set contains the center, so all lengths but the largest are
at most one. The sum of reciprocals does not increase if the largest set absorbs any unused
length and each other length is then raised to one at its expense, since the largest length
remains at least $7-j$. Hence the ratio is at most $(j-2)/(j-1+1/(7-j))$, that is, $4/9$,
$3/5$ and $2/3$. Uniform play on the six arms, with the center assigned to one of them,
attains $2/3$.

For the lower bound on $V_2$, the attacker takes with probability $p$ a uniformly chosen
arm without the center, and otherwise a uniformly chosen pair of arms with the center. If
one trap is at the center, at least five single arms survive. If neither is there, at least
four arms and hence six of the fifteen pairs survive. The two guarantees in arm units are
\[
 \frac56p\qquad\text{and}\qquad
 \frac46p+2\frac6{15}(1-p).
\]
Equating them gives $p=24/29$ and a guarantee of $20/29$. Dividing the guarantees
$2/3$ and $20/29$ by six gives the normalized values in the statement.
\end{proof}

\begin{samepage}
\section{Conclusion}

A single partition attains the value of the one-trap game on every tree, as Lidbetter and
Lin~\cite{LL26} conjectured, and for arbitrary reward measures. The component rewards at a
centroid determine which components to keep separate and which to merge with the centroid.
The matching defense also uses the distribution of rewards within each component.

On general networks, overlap can improve the attacker's guarantee. The best partition
retains at least $8/(10-\sqrt2)$ of the value, and at least $26/27$ when a centroid
exists. Both bounds are sharp. For length rewards, a linear-time algorithm constructs
a partition strategy and a defense that certify these guarantees, even when it misses the
best partition. Exact play is harder: deciding whether the normalized value reaches $1/4$
is NP-hard, and on some networks every optimal attack has infinite support.

Two questions remain open. Can a polynomial-time algorithm use overlapping regions to
guarantee a larger fraction of the value? With two traps, how large can the loss from a
single partition be on a tree?
\label{mainend}
\end{samepage}

\clearpage
\begin{center}{\Large\bfseries Electronic companion}\end{center}
\ecpart{section}\ecpart{theorem}\ecpart{lemma}\ecpart{proposition}\ecpart{corollary}\ecpart{equation}\ecpart{figure}

\section{Existence of the value}\label{app:value}

We adapt the discretization argument of Lidbetter and Lin~\cite[Theorem~2]{LL26}
to the one-trap game of Section~\ref{sec:game}. Since an arbitrarily short interval may
carry a large reward at a point mass, we bound the reward of each open cell and treat
its endpoints separately. Compactness then gives the defender an optimal strategy.

If a connected set $S$ contains two points inside an arc but omits a point between
them, then any path in $S$ joining the two points must leave the
arc through one end and return through the other. Thus, on each arc,
\begin{equation}\label{eq:arcwise}
\text{$S$ meets the interior in at most two intervals, each reaching an end if there are two.}
\end{equation}
In particular, $S$ is Borel. Averaging over the trap gives $\underline v\le\overline v$.

A \emph{grid} is a finite set $G$ of points of $Q$ that contains all nodes. Its
\emph{cells} are the open segments between consecutive grid points on each arc.
The cells and the individual grid points partition $Q$ into \emph{elements}.
In the \emph{grid game} the attacker chooses a connected union $S$ of elements
and the defender traps one element. The attacker earns $\nu(S)$ if $S$ avoids
that element and zero otherwise. This finite game has a value $V_G$ and optimal
strategies for both players.

A simple path between grid points cannot turn back inside a cell. Hence, for any connected set $S$,
\begin{equation}\label{eq:cells}
\text{any two points of $G$ in $S$ are joined by a path of points of $G$ and of cells that lie in $S$.}
\end{equation}

\begin{proposition}\label{prop:value}
Let $Q$ be a network with $E$ arcs and let $\nu$ be a finite nonnegative Borel measure on $Q$.
\begin{enumerate}[label=\textup{(\alph*)},leftmargin=*]
\item $\underline v=\overline v$. Hence the game has a value $V(Q,\nu)$, and the attacker can guarantee every
amount below $V(Q,\nu)$ with a finite strategy.
\item The defender has an optimal strategy: a probability measure $\mu$ with
$\nu(S)\bigl(1-\mu(S)\bigr)\le V(Q,\nu)$ for every connected set $S$.
\item If every cell of a grid $G$ has reward at most $\delta$, then $V_{G}\le V(Q,\nu)\le V_{G}+2E\delta$.
\end{enumerate}
\end{proposition}

\begin{proof}
First, let $G$ be a grid whose cells have reward at most $\delta$. A grid attack earns
the same payoff against a point as against its element, so $V_G\le\underline v$.
An optimal grid defense $\mu_G$ yields a defense $\mu$ on $Q$ by placing each
element's probability at one of its points.

Given a connected set $S$, let $S^-$ be the union of the elements contained in $S$.
It is empty or connected. Indeed, a simple path in $S$ between two points of $S^-$
traverses each intermediate cell completely, as in \eqref{eq:cells}, and its
endpoint cells, if any, are already in $S^-$. In particular, a union of elements is
connected if and only if its elements induce a connected subgraph of the incidence
graph joining each cell to its endpoints. One direction follows by tracing these
paths, and the other by joining cells through their common included endpoints.

By \eqref{eq:arcwise}, at most two cells per arc meet $S$ without lying in it.
All grid points in $S$ belong to $S^-$, so no reward at these points is lost.
Thus $\nu(S)\le\nu(S^-)+2E\delta$ and $\mu(S)\ge\mu_G(S^-)$, giving
\[
\nu(S)(1-\mu(S))\le\nu(S^-)(1-\mu_G(S^-))+2E\delta\le V_G+2E\delta .
\]

Second, grids with cell rewards at most $\delta$ exist for every $\delta>0$.
On each arc, starting at $s=0$, we take the largest $t$ up to the far endpoint
with $\nu((s,t))\le\delta$ and repeat from $t$. Here $t>s$ by continuity of the
measure, and the largest $t$ exists by left continuity in $t$. The disjoint half-open
intervals $(s,t]$ of all steps but the last have reward at least $\delta$ each, so
the process terminates, even with atoms.
Since $V_G\le\underline v\le\overline v\le V_G+2E\delta$, letting $\delta$ tend
to zero proves (a). The same bounds for any fixed grid give (c).

Third, every nonempty connected set $S$ is an increasing union of compact connected
subsets. Indeed, we exhaust each of its finitely many intervals by compact
subintervals and add the nodes of $S$. For connectedness, we join a fixed point of
each interval and each node to a common point by a path in $S$, keep these finitely
many compact paths throughout, and choose each subinterval to contain its fixed point.
Continuity from below now gives, for every $\mu$,
\begin{equation}\label{eq:closed}
\sup_S\nu(S)(1-\mu(S))=\sup_{K\ \mathrm{compact,\ connected}}\nu(K)(1-\mu(K)).
\end{equation}
For compact $K$, $\mu\mapsto\mu(K)$ is upper semicontinuous under weak convergence
\cite{Bil99}. Thus the right side is a supremum of lower semicontinuous functions of
$\mu$. It attains its minimum on the weakly compact space of probability measures on
$Q$ \cite{Bil99}, which proves (b).
\end{proof}

\section{The network of Figure~5 of \texorpdfstring{\cite{LL26}}{Lidbetter and Lin}}\label{ec:n5}

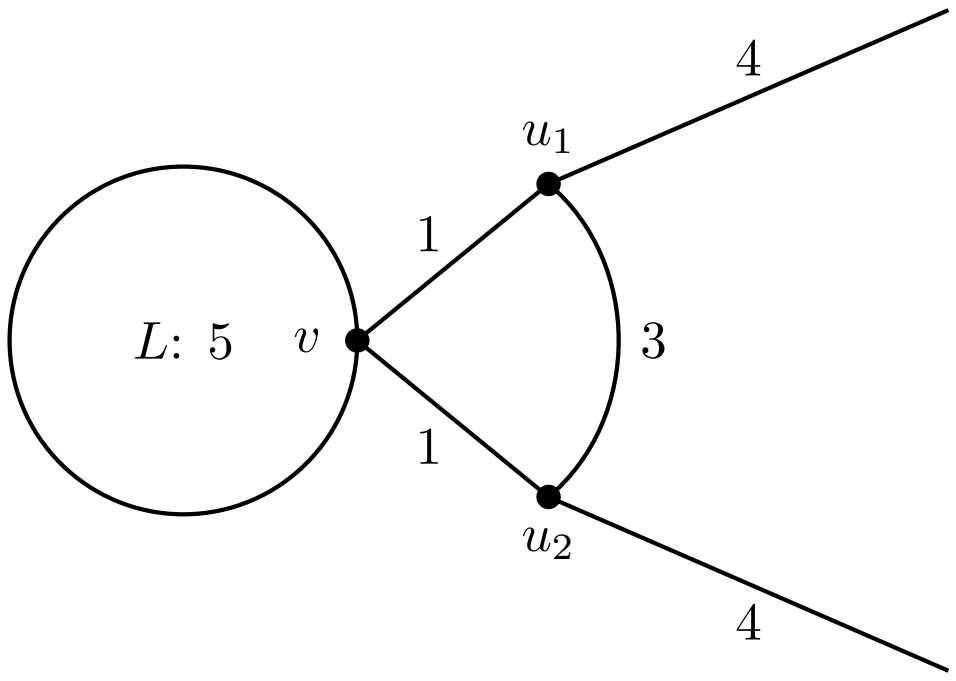
\begin{figure}[ht]
\centering
\begin{tikzpicture}[scale=1.15,every node/.style={font=\small}]
\draw[thick] (-1,0) circle (1);
\coordinate (v) at (0,0); \coordinate (u1) at (1.1,0.9); \coordinate (u2) at (1.1,-0.9);
\draw[thick] (v)--(u1) node[midway,above left=-2pt]{$1$};
\draw[thick] (v)--(u2) node[midway,below left=-2pt]{$1$};
\draw[thick] (u1) to[bend left=50] node[midway,right]{$3$} (u2);
\draw[thick] (u1)--(3.4,1.9) node[midway,above]{$4$};
\draw[thick] (u2)--(3.4,-1.9) node[midway,below]{$4$};
\node at (-1,0) {$L$: $5$};
\fill (v) circle (2pt) node[left=3pt]{$v$};
\fill (u1) circle (2pt) node[above=2pt]{$u_{1}$};
\fill (u2) circle (2pt) node[below=2pt]{$u_{2}$};
\end{tikzpicture}
\caption{The network $N_{5}$; lengths in units of $1/18$.}\label{fig:n5}
\end{figure}

Let $N_{5}$ be the network of Figure~\ref{fig:n5}: nodes $v,u_{1},u_{2}$; a loop $L$ at $v$ of length
$5/18$; arcs $e_{1}=vu_{1}$ and $e_{2}=vu_{2}$ of length $1/18$; an arc $e_{3}=u_{1}u_{2}$ of length $3/18$;
and pendant arcs $P_{1}$ at $u_{1}$ and $P_{2}$ at $u_{2}$ of length $4/18$. It has no centroid and no
connected split into halves, and Lidbetter and Lin~\cite{LL26} leave it for further investigation.

\begin{proposition}\label{prop:n5}
$V(N_{5})=20/81$.
\end{proposition}
\begin{proof}
We measure lengths and probabilities in eighteenths. Consider the arcs $L$, $P_1$
and $e_1$ with their endpoints. This set and its complement are connected and have lengths $10$ and $8$,
so Lemma~\ref{lem:partition} gives $V\ge80/324$.

For the upper bound, the defender starts from the uniform distribution and moves the
probability of each $P_i$ to $u_i$ and one fifth of that of the loop to $v$.
Let $\ell$ be the length of a connected set and $M$ the probability it captures.
We need $\ell(18-M)\le80$.
A set missing all three triangle nodes lies on one pendant arc, one triangle arc
or the loop. In the first two cases $\ell\le4$ suffices. On the loop,
$\ell(18-4\ell/5)\le5\cdot14$ for $\ell\le5$.

If the set contains a triangle node, we may add each pendant arc whose node it
contains, as this adds no probability. Then $M\ge\ell$, since the set meets a pendant
arc or the loop only through its node. Thus $\ell(18-M)\le81-(\ell-9)^2$, leaving
only $8<\ell<10$ to check. With just one node the length is at most $8$.
With both $u_1$ and $u_2$ it is at least $10$, since joining them requires at least
two units in addition to the pendant arcs. Otherwise the set contains $v$
and exactly one $u_i$. The arcs $P_i$ and $e_i$ use five units, so at most $\ell-5$
units lie on the loop. Hence
\[
M-\ell\ge1-(\ell-5)/5=(10-\ell)/5,\qquad
\ell(18-M)\le80-\tfrac45(10-\ell)^2 .
\]
This proves the upper bound.
\end{proof}

Thus $V(N_{5})=b(1-b)$ with $b=10/18$: the attacker's best connected split is optimal, and the value is
strictly below the bound $1/4$ of Lemma~\ref{lem:quarter}.

\section{Stability: the full statement and its proof}\label{ec:stability}

Parts (a) and (c) of the following statement are parts (a) and (b) of
Corollary~\ref{cor:stability}.

\begin{corollary}[Stability, full form]\label{cor:stability-full}
Let $Q$ be a network without a centroid and without a connected split into two sides of length $1/2$, and
let $d$ and $H_{1},H_{2},H_{3}$ be as in Lemma~\ref{lem:sweep}. Then
\[
V(Q)\ \le\ \Bigl(C-\tfrac14\bigl(d-\tfrac13\bigr)^{2}\Bigr)\,d\,(1-d)\ \le\
\Bigl(C-\tfrac14\bigl(d-\tfrac13\bigr)^{2}\Bigr)\,\Vp(Q) .
\]
If $d\le\tfrac13+\tfrac1{96}$, then also
\[
V(Q)\ \le\ \Bigl(C-\tfrac12\bigl(d-\tfrac13\bigr)\Bigr)\,d\,(1-d)\ \le\
\Bigl(C-\tfrac12\bigl(d-\tfrac13\bigr)\Bigr)\,\Vp(Q) .
\]
Consequently:
\begin{enumerate}[label=\textup{(\alph*)},leftmargin=*]
\item $V(Q)<C\,\Vp(Q)$ for every network $Q$: the constant $C$ of Theorem~\ref{thm:ratio} is not attained.
More precisely, $V(Q)\le\bigl(C-\tfrac1{384}(d-\tfrac13)\bigr)\,\Vp(Q)$ for every network $Q$ without a
centroid and without a connected split into two sides of length $1/2$.
\item Let $0\le\delta\le1/30$, and let $Q$ be a network with $V(Q)\ge(C-\delta)\,\Vp(Q)$. Then $Q$ has no
centroid and no connected split into two sides of length $1/2$, and for $i=1,2,3$
\[
d\ \le\ \tfrac13+2\sqrt\delta,\qquad \tfrac13-4\sqrt\delta\ \le\ \lambda(H_{i})\ \le\ \tfrac13+2\sqrt\delta,
\qquad \lambda\bigl(Q\setminus(H_{1}\cup H_{2}\cup H_{3})\bigr)\ \le\ 12\sqrt\delta .
\]
\item If $\delta\le1/36864$ in \textup{(b)}, then for $i=1,2,3$
\[
d\ \le\ \tfrac13+2\delta,\qquad \tfrac13-4\delta\ \le\ \lambda(H_{i})\ \le\ \tfrac13+2\delta,
\qquad \lambda\bigl(Q\setminus(H_{1}\cup H_{2}\cup H_{3})\bigr)\ \le\ 12\delta .
\]
\end{enumerate}
\end{corollary}
\begin{proof}
Let $t=d-1/3$. The quadratic estimate is Lemma~\ref{lem:three-defense} applied to
$A_i=H_i\cup\{x_i\}$, and $d(1-d)\le\Vp$ by Lemma~\ref{lem:sweep}(a).

For the linear estimate, suppose $0<t\le1/96$, write $\kappa=C-1$ and let
\[
U=(C-t/2)d(1-d),\qquad \eta=(\kappa-t/2)(1-d)/d .
\]
The defender places a fraction $\eta$ of the probability equally on the three points
$x_i$ and spreads the rest uniformly over $Q$. The calculation for sets of length at
most $d$ is then that of Lemma~\ref{lem:three-defense}, and each point $x_i$ carries
$\eta/3$. We use
\begin{equation}\tag{$\ast$}\label{eq:first-power}
U-\frac{2C}{9}
=t\left[C(1/3-t)-\tfrac12 d(1-d)\right]>\frac t6 ,
\end{equation}
since $C>1$, $t\le1/96$ and $d(1-d)\le1/4$.

First, a set of length $x\le d$ earns at most $d(1-d)+\eta d^2=U$.
This covers every set missing all three points, since the part of $Q$ outside
the sets $H_i$ has length at most $6t\le d$. Second, a set with exactly one of the
points has $x\le4d-1\le3/8$.
As $\eta\le2\kappa<3/20$, its payoff is at most
\[
x(1-x)+\eta x(x-1/3)\le\frac{15}{64}+\frac{3}{20\cdot64}<\frac{2C}{9},
\]
which is less than $U$ by \eqref{eq:first-power}. Third, with at least two of the
points, completing the square bounds the payoff by
\[
g(\eta)=\frac{(1-2\eta/3)^2}{4(1-\eta)}
=\frac{4(1-\eta)+4+(1-\eta)^{-1}}{36}.
\]
Here $g(2\kappa)=2C/9$, $g'\ge-1/12$, and
$0\le2\kappa-\eta=t(3\kappa+(1-d)/2)/d\le(9\kappa+1)t<2t$.
Thus $g(\eta)\le2C/9+t/6<U$ by \eqref{eq:first-power}.

For (a), we use the linear estimate if
$t\le1/96$ and $t^2/4\ge t/384$ otherwise;
networks with a centroid or a split into halves have ratio at most $27/26<C$.
In (b), $C-\delta\ge C-1/30>27/26$ excludes both cases, and the quadratic
estimate gives $t\le2\sqrt\delta$. In (c) this implies $t\le1/96$, so the
linear estimate gives $t\le2\delta$. In both cases the remaining bounds follow
from $1/3-2t\le\lambda(H_i)\le1/3+t$ and the bound $6t$ above.
\end{proof}

\section{The triangle with arcs of length 1/40 and loops of length 1}\label{ec:triangle}

\begin{proof}[Proof of Proposition~\ref{prop:irrational}]
We work before scaling, as in the proof of Theorem~\ref{thm:ratio}(c), with $\varepsilon=1/40$ and
total length $T=3+3\varepsilon=123/40$. In these units the value is $TV$.
The split in that proof gives
$\Vp=(1+2\varepsilon)(2+\varepsilon)/T^2=378/1681$. Let
\[
 y=3-\sqrt{185}/10,\qquad d=1/(1+y^2),\qquad v=1-d .
\]

For the upper bound, let the defense $\mu$ have probability $m_0=1/3-(1+\varepsilon)d$
at each node and density $d$ on the entire network. Since $y>8/5$, we have $d<2/7$, $v>5/7$ and $m_0>0$, so
$\mu$ is a probability measure.
The identity $y^2-6y+7+6\varepsilon=0$ gives $1-2m_0=2dy$.
A connected set of length $x$ containing at least two triangle nodes therefore earns
at most $dx(2y-x)=v-d(x-y)^2$, with equality at $v$ precisely for two nodes and $x=y$.
A set missing all nodes has $x\le1$ and earns $x(1-dx)\le1-d=v$, with equality
only for a loop without its node. Finally, a set with one node has $x\le1+2\varepsilon$.
Its payoff $x(1-m_0-dx)$ increases up to this bound, since the derivative there is
$2/3-(1+3\varepsilon)d>0$. Its maximum is at most
$(1+2\varepsilon)(2/3-\varepsilon d)\le7/10<v$.

For the lower bound, let $z=2+2\varepsilon-y\in(0,1)$ and $Z=3z+3/y$. The attack is
that of the proof of Theorem~\ref{thm:ratio}(c) with a continuous choice of gap. It
chooses each loop without its node with probability $z/Z$. With probability $1/(yZ)$ for
each cyclic pair $i,i+1$, it takes those nodes with their loops, the arc joining them and
the next arc without its far endpoint, and omits from the two loops, concatenated into a
circle of length two, a gap of length $z$ starting at a uniform point, always retaining
both nodes. The resulting set is connected and has length $y$.

Each node and each triangle arc interior lies in the sets of two pairs, so a trap there
removes $2/Z$ from the expected reward. At a loop interior point it removes
$[z+2(1-z/2)]/Z=2/Z$. Thus the payoff is constant. Every set used earns $v$ against $\mu$ by
the equality cases above, so this constant is $v$. Substituting $y$ in $V=v/T$ gives the stated
irrational value.

Finally, suppose that a finite attack is optimal.
It earns at least $v$ against each point and exactly $v$ on
average against $\mu$. Since $\mu$ charges each node and has positive density,
the payoff equals $v$ at all nodes and almost everywhere in length.
Every set in the support must also earn $v$ against $\mu$. By the equality cases above,
the only possibilities are loops without their nodes and sets of length $y$ containing
two nodes. The latter have positive total probability, as loops alone earn $1>v$ at
every node.

We condition on the second type and write $p_i$ for the probabilities of its sets $X_i$.
The conditional probability of missing the trap is the same at all three nodes,
since the loop contribution there is constant. Each $X_i$ misses exactly one node,
so this probability is $1/3$. It is also $1/3$ almost everywhere on the triangle
arcs, where the loop contribution is unchanged. On each loop $j$ the contribution
from the first type is again constant away from its node. Since all sets of the second type have length $y$, this conditional probability
is some constant $\alpha_j$ almost everywhere on that loop.

We subdivide the arcs and loops at the finitely many boundary points of the $X_i$
and let $M_{ci}=\mathbf1\{c\cap X_i=\varnothing\}$ for each open cell $c$.
The numbers $p_i$ and $\alpha_j$ then solve the rational linear system
\[
\sum_i p_i=1,\qquad
\sum_i M_{ci}p_i=
\begin{cases}
1/3 & \text{on triangle cells},\\
\alpha_j & \text{on cells of loop }j .
\end{cases}
\]
Gaussian elimination therefore gives a rational solution in the unknowns $p_i,\alpha_j$.
Only the equalities matter, so its entries need not be nonnegative.
Multiplying each cell equation by its length and summing gives, since every $X_i$
omits length $3+3\varepsilon-y$,
\[
\varepsilon+\alpha_1+\alpha_2+\alpha_3=3+3\varepsilon-y .
\]
Thus $y-2\varepsilon$ is rational, even when the cell lengths are irrational.
This contradicts $y=3-\sqrt{185}/10$ and $\varepsilon=1/40$.
\end{proof}

\section{The running example}\label{ec:example}

This section verifies the remark after Corollary~\ref{cor:lengths} on the tree $\mathcal{T}$.
With length rewards, Example~\ref{ex:tree} gives $W=2/9$ by separating $C_1$ from the rest.
Adding six units at $x^*$ raises the total reward from $18$ to $24$.
The components still have rewards $6,5,5,2\le12$, so $x^{*}$ is a
$\nu$-centroid. For $j=1$ the attacker uses $C_{1}$ and the rest, with rewards $6$ and $18$, and guarantees
$1/(\tfrac16+\tfrac1{18})=\tfrac92$ units. For $j=2$ the sets are $C_{1}$, $C_{2}$ and the rest, with rewards
$6$, $5$ and $13$, and the guarantee is $2/(\tfrac16+\tfrac15+\tfrac1{13})=780/173\approx4.509$. For $j=3$
and $j=4$ the guarantees are $360/83\approx4.337$ and $120/37\approx3.243$. Hence the value is $780/173$
units: the extra reward makes it worthwhile to split off a second component.

\section{Implementation and connected splits}\label{ec:missed}

\subsection{Computing the sweep intervals}\label{ec:implementation}

The procedure of Corollary~\ref{cor:algorithm} subdivides each loop twice. For every other
arc it lists the endpoint indices in increasing order, and two stable bucket sorts, first
by the second index and then by the first, group the parallel arcs. All but one arc in
each group are subdivided once. There are at most $m+1$ original nodes, so grouping and
subdivision take $O(m)$ operations. The lengths of the subarcs of an arc sum to its length.

For the sink block $B$ and its $st$-numbering in Lemma~\ref{lem:sweep}, let
$b_i^-,b_i^+$ be the total lengths of the arcs of $B$ incident to $v_i$ from earlier and
later nodes, respectively. One pass over the arcs gives all these totals. When $v_{i+1}$
enters the prefix, its arcs to earlier nodes become internal and its arcs to later nodes
become crossing arcs. Thus
\[
\alpha_1=h_s,\quad\gamma_1=b_1^+,\qquad
\alpha_{i+1}=\alpha_i+h_{v_{i+1}}+b_{i+1}^-,\quad
\gamma_{i+1}=\gamma_i-b_{i+1}^-+b_{i+1}^+ .
\]
These recurrences give all $J_i=[\alpha_i,\alpha_i+\gamma_i]$ in $O(m)$ operations.

\subsection{A sweep that misses a split into halves}

\begin{proof}[Proof of Corollary~\ref{cor:algorithm}(c)]
We use the three attachments from part (b), following Chleb\'ikov\'a \cite{Chl96}.
In any split into halves neither side fits inside an $H_i$, so each $H_i$ lies on the
side of $x_i$. Two attachments then lie on the same side, which forces
$2(1-2d)\le1/2$, that is, $d\ge3/8$.

For the example, let the triangle nodes $y_1,y_2,y_3$ have pendant arcs of lengths
$3,3,2$ and opposite triangle arcs of lengths $3,3,1$, in units of $1/15$.
Removing any point leaves a component of length at least $12$, so there is no
centroid. The sink block is the triangle, and the two endpoints of the numbering
must be $y_1,y_2$ in either order. The intervals are $[3,7]$ and $[8,12]$, giving
$d=7/15$. Yet $y_1$, $y_2$, their pendant arcs, the arc joining them and a half-unit
from $y_1$ toward $y_3$ form a connected half with connected complement.
\end{proof}

We turn to Proposition~\ref{prop:hard}. The bound for a no-instance is the best that the
defense $\mu$ of its proof gives. In the notation of that proof, let $k=1$ and $c_{1}=1$, so that
$c_{0}=2$, $A=13$, $E=26$ and
$T=702$. The ladder without four of the points $x_{i}$, together with the pendant arcs at the other three,
which belong to copies of $c_{0}$, is a connected set of length $26+3\cdot104=338$ and probability
$338/702=13/27$. Its payoff is $\tfrac{13}{27}\cdot\tfrac{14}{27}=\tfrac14-\tfrac1{4\cdot27^{2}}$.

\section{Rewards other than lengths: the proof of Theorem~\texorpdfstring{\ref{thm:weighted}}{3}}\label{ec:weighted}

We use the weighted graphs $(\Gamma,w)$ and the notation of Section~\ref{sec:weighted}.

\begin{lemma}[Three bundles]\label{lem:bundles}
Let $(\Gamma,w)$ be a weighted graph without a centroid. Then the vertices can be divided into two connected
sets of weight $1/2$, or there are a number $d$ with $1/3\le d<1/2$, three distinct vertices
$x_{1},x_{2},x_{3}$ and pairwise disjoint sets of vertices $H_{1},H_{2},H_{3}$ with $x_{i}\in H_{i}$ and the
following properties.
\begin{enumerate}[label=\textup{(\alph*)},leftmargin=*]
\item The vertices can be divided into two connected sets of weights $d$ and $1-d$.
\item Every arc with exactly one end in $H_{i}$ has that end at $x_{i}$.
\item $1-2d\le w(H_{i})\le d$ for $i=1,2,3$.
\end{enumerate}
\end{lemma}

This is Lemma~\ref{lem:sweep} for weights. The set $H_{i}$ now contains its point of attachment, and
$d=1/3$ is possible, when the three sets carry all the weight. Part (a) with $d\ge1/3$, and part (c) for
the three heaviest vertices of a block, follow from Lemma~7 and Theorem~6(b) of Chleb\'ikov\'a
\cite{Chl96}. We give a proof by a numbering, which is the one that the procedure of
Section~\ref{sec:weighted} uses.

\begin{proof}
We orient the block--cut tree as in the proof of Lemma~\ref{lem:sweep}, now directing
each cut vertex toward the unique component of weight greater than $1/2$.
There are at least two vertices, since a single vertex is a centroid.
Let $B$ be a sink block and, for a vertex $x$ of $B$, let $H_x$ consist of $x$ and all
components of $\Gamma-x$ that do not meet $B$. The component containing $B-x$ is the heavy
one by the orientation, or by uniqueness if $x$ is not a cut vertex.
Thus $h_x=w(H_x)<1/2$. By the block--cut tree the sets $H_x$ partition the vertices,
are connected, and meet the rest of the graph only through $x$.
In particular, $B$ has at least three vertices, since two weights below $1/2$
cannot sum to one.

Let $s$ and $t$ be the vertices of $B$ with the two largest $h_x$, and consider an
$st$-numbering as in Lemma~\ref{lem:sweep}. Each prefix $A_i=\bigcup_{j\le i}H_{v_j}$ and its
complement are connected for $1\le i<N$. The intervals $J_i$ of that proof
are now singletons $\{\alpha_i\}$, with $\alpha_i=w(A_i)$, since the arcs
carry no weight. In particular,
\[
\alpha_1=h_s,\qquad \alpha_{N-1}=1-h_t,\qquad
\alpha_{i+1}-\alpha_i=h_{v_{i+1}} .
\]
If $d=\max_i\min(\alpha_i,1-\alpha_i)<1/2$, the consecutive prefixes
straddling $1/2$ again give $1-2d\le h_{v_{i+1}}\le h_t\le h_s\le d$.
These three bundles suffice, and they imply $d\ge1/3$ because their weights sum to at
most one. Equality $d=1/2$ gives the first alternative.
\end{proof}

\begin{proof}[Proof of Theorem~\ref{thm:weighted}]
(a) With a centroid $x^*$, let $a_i$ be the component weights of $\Gamma-x^*$ and
$r_0=w(x^*)$. If all the weight is at $x^*$, trapping it gives value zero.
Otherwise we omit zero-weight components from the list and keep them in the part
containing $x^*$. Each admissible $J$ in \eqref{eq:Wnu} defines a connected
partition, so $W\le\Vp(\Gamma,w)$.

In fact $W=\Vp$. Any partition transfers to a star as in
Proposition~\ref{prop:bestpart}(a), with arms of lengths $a_i$, length reward on the arms
and the remaining reward $r_0$ at the center. The part containing the centroid receives
this atom and an initial segment in each arm with reward equal to its share of that
component, and parts of zero weight can be ignored. Theorem~\ref{thm:tree} then bounds
the guarantee of the partition by $W$.
This argument applies also to a network with a reward measure and a centroid.

The proof of Lemma~\ref{lem:profile} gives the same defense with density relative
to the reward, since its upper bound allows fractional omissions. The residual
$1-A_j-ra_{j+1}$ now includes $r_0$. The bound $U_*\le27W/26$ still holds.
For $a_1<1/3$ the interpolation of Theorem~\ref{thm:ratio}(a) applies,
since the bounds $a/c\le1/2$ and $cR_j\ge2$ use only the order of the
component rewards and $1-A_j-ra\ge1/2$. For $a_1\ge1/3$ the parallel-arc construction of
Section~\ref{ec:profile} with the
atom $r_0$ at the center still gives every rational lower bound in \eqref{eq:profile}.
The mixture in \eqref{eq:cbound}, now drawing the trap from the reward with probability
$p$ and placing it at the center otherwise, bounds all these examples and gives the same
estimate.
The fractional search of Section~\ref{ec:profile} stops at the last piece
if neither stopping test has fired earlier. For the ratio alone, the defense with
$v=\min\{27W/26,1/4\}$ suffices, with the trap drawn from the reward itself
when $v=1/4$.

Without a centroid, a division into halves is optimal by the defense $w$ and
Lemma~\ref{lem:partition} with weights. Otherwise let $d$, $H_i$ and $x_i$ be as in
Lemma~\ref{lem:bundles}. By its part (b), every connected set meeting $H_i$ and its
complement contains $x_i$, so Lemma~\ref{lem:three-defense} applies with
$A_i=H_i$ and $\rho=w$, giving $V(\Gamma,w)\le Cd(1-d)\le C\Vp(\Gamma,w)$.

(b) A single grid suffices. We subdivide the open arcs into cells of reward at most $1/4$:
on an open arc of reward $b$, we insert its quantiles at all positive multiples of $1/4$
strictly below $b$, counting repeated locations just once. At a quantile of level $t$
the reward strictly to its left is at most $t$ and that up to and including it is at least
$t$. Hence every open cell meets the bound, even with atoms, and there are at most three
new points on the entire network. We give the incidence graph of Proposition~\ref{prop:value}
the weights of the corresponding elements. A connected partition of this graph lifts to
$Q$ with the same rewards.

We first relate the centroids.
A centroid of the network makes its element a graph centroid, since each component
after deleting the element lies in a single piece after deleting the point.
Conversely, a graph centroid representing a point is a network centroid.
If a cell is a graph centroid, deleting it leaves at least two components, since its
complement has reward at least $3/4$, and hence exactly two, one at each end.
Let their rewards be $L,R\le1/2$. We collapse them to the two endpoints of the closed
segment and take a median of the resulting measure. This is a network centroid,
since the two strict sides have reward at most $1/2$; if the median is an endpoint,
the branches on its outer side together have reward at most $1/2$.
Explicitly, the median is the left endpoint when $L=1/2$, the right endpoint when
$R=1/2$ and $L<1/2$, and otherwise the cell quantile at level $1/2-L$.
We insert the median if necessary and use the centroid construction of part (a)
directly on the pieces, with density relative to $\nu$.

If $Q$ has no centroid, neither has the incidence graph, and
the split of Lemma~\ref{lem:bundles} lifts to $Q$. For $d\ge3/8$ the defense is $\nu$ itself.
For $d<3/8$ each of the three bundles $H_i$ in the proof has weight at least
$1-2d>1/4$, and its vertex $x_i$ cannot be a cell. Indeed, a cell has degree at most two,
and in the sink block, which has at least three vertices, both incident edges
would be in that block, so that its bundle would be the cell alone.
Consequently the three vertices $x_i$ are points of $Q$. Removing $x_i$ separates
the other elements of $H_i$ from the outside, also on the network by the
incidence correspondence. Lemma~\ref{lem:three-defense} now applies to the
unions of elements with $\rho=\nu$, including against attacks that cut cells.
Thus the same upper bound holds without a grid error.

The incidence graph has linear size. The graph procedure, at most one median
query beyond the subdivision, and a scan of the resulting elements suffice.
In all cases the returned parts of positive reward are chosen with inverse-reward
probabilities, as in Corollary~\ref{cor:algorithm}.
\end{proof}

On a weighted graph, the procedure uses the block--cut tree of
Corollary~\ref{cor:algorithm} with three changes. Each cut vertex
receives its own weight and each block the sum over its noncut vertices. Noncut vertices
are tested separately, by comparing their complementary weight with $1/2$. The prefix
selection allows a positive centroid weight and skips components of zero weight. If all
weight is at a vertex, the defender traps it and the attack is the full vertex set, which
gives $g=U=0$.

For arbitrary reward measures the construction takes $O(m)$ operations and queries
if we can query masses of points and arc intervals and locate quantiles on intervals.
The defense is specified by multiples of the reward measure on finitely many elements
and by point masses. The count excludes the internal cost of
these queries and of sampling from the specified measure.

\section{Piece lengths at a centroid: sharpness and the two searches}\label{ec:profile}

\begin{proof}[Proof of Lemma~\ref{lem:profile}, the supremum]
Let $r=k/N$ be rational in \eqref{eq:profile}, and write
$a=a_{j+1}$, $y=1-A_j-ra$, $Z=R_j+r/a+1/y$.
In the star, we replace arm $j+1$ by $N$ parallel arcs of length $a/N$ from the center to
one new node. Removing the center leaves these arcs joined at that node, hence the piece
lengths are unchanged. In units of $1/Z$, the contribution (probability times length)
of the attack is one for each of the
first $j$ arms without the center (the leaf included), $r$ for the entire parallel piece
without the center,
and one for a random connected set of length $y$. This last set consists of the center,
all later arms and $N-k$ uniformly chosen parallel arcs with the new node excluded.
Dividing each contribution by the length of its set gives probabilities, which sum to one.
At an interior point of a parallel arc the removed contribution in these units is
$r+(1-r)=1$. At the new node it is $r$, and elsewhere it is one.
The guarantee is therefore $(j+r)/Z$. Rational approximation from below and continuity
give the supremum. The number of arcs may vary.
\end{proof}

For instance, lengths $(2/5,3/10,3/10)$ force $V=W=U_*=6/25$ even if the
pieces have cycles. For $(3/8,3/8,1/4)$ the sharp lower and upper bounds are $15/64$ and
$6/25$, the latter attained with three parallel arcs. In both cases the $j=0$
term increases up to $r=1$, and only $j=1$ remains. For $j=1$ the derivative
of the ratio has the sign of $H-(1+r)H'$, where $H$ is its denominator.
This expression decreases, vanishing at $r=0$ in the first case and at the
right endpoint $r=1/3$ in the second.

We now describe the search of part (a) of Corollary~\ref{cor:algorithm}, which uses
selection in place of sorting. Ties among the $a_i$ are broken by index. The proof uses
ranks, but the search does not sort.
With $A_j,R_j$ as in Lemma~\ref{lem:profile}, let $c_j=1-A_j$ and $H_j=R_j+1/c_j$
for $c_j>0$, so that $H_0=1$. The successive differences
\[
 \Delta_j=H_j-H_{j-1}=\frac1{a_j}+\frac1{c_j}-\frac1{a_j+c_j}
\]
are nondecreasing. Indeed, the expression is decreasing in each argument, and both
arguments weakly decrease from $j$ to $j+1$, since $a_{j+1}\le a_j$ and
$a_{j+1}+c_{j+1}=c_j$.
Moreover, $j/H_j\ge(j-1)/H_{j-1}$ if and only if $H_j-j\Delta_j\ge0$, and these test
values are nonincreasing because their successive differences are
$-j(\Delta_{j+1}-\Delta_j)$. The search therefore returns the last passing rank, where
$c_j=0$ counts as a failure.

At each stage the search finds the median of the remaining entries by linear-time
selection \cite{BFPRT73}, partitions about it, and tests its rank using the count, sum
and reciprocal sum of the larger entries, including the totals from ranks already
accepted. If the pivot passes, the search stores it as a candidate, adds the accepted
prefix to the totals and continues among the smaller entries. Otherwise it continues
among the larger entries.
Each stage discards the pivot and at least one of the two sides, that is, at least half
of the remaining entries, so the work over all stages is $O(q)$. A final scan identifies
the selected pieces. The same test applies to Lemma~\ref{lem:W}(b) when $c_q>0$.

Finally, we evaluate $U_*$.
For $x=j+r$ in \eqref{eq:profile} let $H(x)=R_j+r/a_{j+1}+1/(1-A_j-ra_{j+1})$.
On the truncated domain $A_j+ra_{j+1}\le1/2$ this function is convex:
it is convex within each interval, and at a change of piece from $a$ to $b\le a$,
with residual length $y\ge1/2$, its derivative jumps by
$(a-b)(1/(ab)-1/y^2)\ge0$. Hence $H-xH'$ is nonincreasing, using one-sided
derivatives at integers, and its sign determines where $x/H$ increases.
The same median search finds the first piece whose right end reaches omitted
length $1/2$ or whose left derivative at its right end gives $H-xH'\le0$.
This monotone test again needs just the prefix totals and the current piece.
On the selected interval, truncated at $1/2$ in omitted length, the maximum is at an
endpoint or at an interior zero of $H-xH'$. With $a=a_{j+1}$ and $y=1-A_j-ra$, the
equation for such a zero is
\[
 (R_j-j/a)y^2+2y-(1-A_j+ja)=0 .
\]
There is at most one interior zero, so at most one input-dependent square root is used.
Comparisons with a rational expression can be made by signs and squaring.
Alternatively, the defense with $v=27W/26$ from Lemma~\ref{lem:profile}, or the
uniform defense if $1/4$ is smaller, gives the stated ratio with no such root.

\end{document}